\newif\ifPreprint
\Preprinttrue

\ifPreprint
  \documentclass[acmsmall,nonacm,natbib=false,screen]{acmart}
\else
  \documentclass[acmsmall,natbib=false]{acmart}
\fi

\usepackage{xeCJK}
\IfFontExistsTF{SimSun}{\setCJKmainfont{SimSun}}{\setCJKmainfont{FandolSong-Regular.otf}}
\IfFontExistsTF{SimHei}{\setCJKsansfont{SimHei}}{\setCJKsansfont{FandolHei-Regular.otf}}
\IfFontExistsTF{FangSong}{\setCJKmonofont{FangSong}}{\setCJKmonofont{FandolFang-Regular.otf}}

\RequirePackage[
  datamodel=acmdatamodel,
  style=acmnumeric,
]{biblatex}
\providecommand{\citep}{\parencite}
\providecommand{\citet}{\textcite}

\usepackage{tikz}
\usetikzlibrary{arrows.meta}
\usepackage[edges]{forest}
\usepackage{adjustbox}
\usepackage{ragged2e}
\usepackage{array}
\usepackage{booktabs}
\usepackage{tabularx}
\usepackage{makecell}
\usepackage{multirow}
\usepackage{tabularray}
\usepackage{mathtools}

\providecommand{\kacattr}{\tikz[baseline=-0.5ex]\fill (0,0) circle (0.285em);}
\providecommand{\kaccond}{\tikz[baseline=-0.5ex]\draw[line width=0.085em] (0,0) circle (0.2425em);}

\definecolor{hiddendraw}{HTML}{1F5E7A}
\definecolor{taxblue}{HTML}{1F5E7A}
\definecolor{taxedge}{HTML}{8A9BB5}
\definecolor{output-black}{HTML}{4A4A4A}
\definecolor{output-white}{HTML}{FFFFFF}
\definecolor{mygreen2}{HTML}{FFF6D8}

\newcolumntype{L}[1]{>{\RaggedRight\arraybackslash}p{#1}}
\newcolumntype{C}[1]{>{\Centering\arraybackslash}p{#1}}

\usepackage{pifont} 

\tikzstyle{leaf}=[
    draw=hiddendraw,
    rounded corners,
    minimum height=1em,
    fill=mygreen2!45,
    text opacity=1,
    fill opacity=.75,
    text=black,
    align=left,
    font=\scriptsize,
    line width=0.7pt,
    inner xsep=4pt,
    inner ysep=2pt,
]

\tikzstyle{middle}=[
    draw=hiddendraw,
    rounded corners,
    minimum height=1em,
    fill=output-white,
    text opacity=1,
    fill opacity=1,
    text=black,
    align=center,
    font=\scriptsize,
    line width=0.7pt,
    inner xsep=4pt,
    inner ysep=2pt,
]

\ifPreprint
  \acmYear{2026}
\else
  \setcopyright{acmlicensed}
  \copyrightyear{2026}
  \acmYear{2026}
  \acmJournal{CSUR}
\fi

\title[Knowledge Access Control for Large Language Models]{Knowledge Access Control for Large Language Models: Foundations, Frameworks, and Techniques}

\author{Yi Sun}
\authornote{These authors contributed equally to this work.}
\orcid{0000-0002-8293-4709}
\affiliation{%
  \institution{National University of Defense Technology}
  \city{Nanjing}
  \postcode{210007}
  \country{China}
}
\affiliation{%
  \institution{National Key Laboratory of Big Data and Decision}
  \city{Changsha}
  \postcode{410073}
  \country{China}
}
\email{sunyi_lgdx@sina.com}

\author{Yu Zheng}
\authornotemark[1]
\orcid{0000-0001-5050-2779}
\affiliation{%
  \institution{Army Engineering University of PLA}
  \city{Nanjing}
  \postcode{210007}
  \country{China}
}
\email{zhengyu87@outlook.com}

\author{Zhengya Wu}
\orcid{0009-0000-6959-5098}
\affiliation{%
  \institution{National University of Defense Technology}
  \city{Nanjing}
  \postcode{210007}
  \country{China}
}
\affiliation{%
  \institution{National Key Laboratory of Big Data and Decision}
  \city{Changsha}
  \postcode{410073}
  \country{China}
}
\email{wuzhenya23@nudt.edu.cn}

\author{Kun Ding}
\orcid{0009-0007-1641-4151}
\affiliation{%
  \institution{National University of Defense Technology}
  \city{Nanjing}
  \postcode{210007}
  \country{China}
}
\affiliation{%
  \institution{National Key Laboratory of Big Data and Decision}
  \city{Changsha}
  \postcode{410073}
  \country{China}
}
\email{dingkun18@nudt.edu.cn}

\author{Xinjian Ma}
\orcid{0000-0002-0845-6710}
\affiliation{%
  \institution{Advanced Institute of Big Data}
  \city{Beijing}
  \postcode{100195}
  \country{China}
}
\affiliation{%
  \institution{National Key Laboratory of Data Space Technology and System}
  \city{Beijing}
  \postcode{100195}
  \country{China}
}
\email{maxinjian@pku.edu.cn}

\author{Wenning Hao}
\orcid{0000-0002-1526-7889}
\affiliation{%
  \institution{Army Engineering University of PLA}
  \city{Nanjing}
  \postcode{210007}
  \country{China}
}
\email{hwnbox@aeu.edu.cn}

\author{Yujian Zhang}
\authornote{Corresponding author.}
\orcid{0000-0002-9531-9828}
\affiliation{%
  \institution{Southeast University}
  \city{Nanjing}
  \postcode{210096}
  \country{China}
}
\email{yjzhang@seu.edu.cn}

\begin{document}

\begin{abstract}
Large language models (LLMs) encode knowledge in shared parameters and may access external resources at inference time, complicating the identification and delineation of protected objects. Knowledge access control (KAC) governs access to this knowledge and the use of model capabilities according to subject permissions and runtime context. We develop an end-to-end analytical framework spanning authorization, authentication, enforcement, and auditing, and organize existing methods into six approaches: parameter and representation control, prompt-based control, authorization decisions, permission-conditioned fine-tuning, permission-aware output control, and retrieval-pipeline control. We synthesize their security properties, authorized utility, deployment trade-offs, and evaluation methods. Open challenges include knowledge boundary characterization, verifiable authorization enforcement, dynamic permission management, adversarial robustness, and comparable evaluation.
\end{abstract}



\maketitle

\section{Introduction}

\subsection{Background}

\begin{figure}[htbp]
\centering
\includegraphics[width=0.98\textwidth]{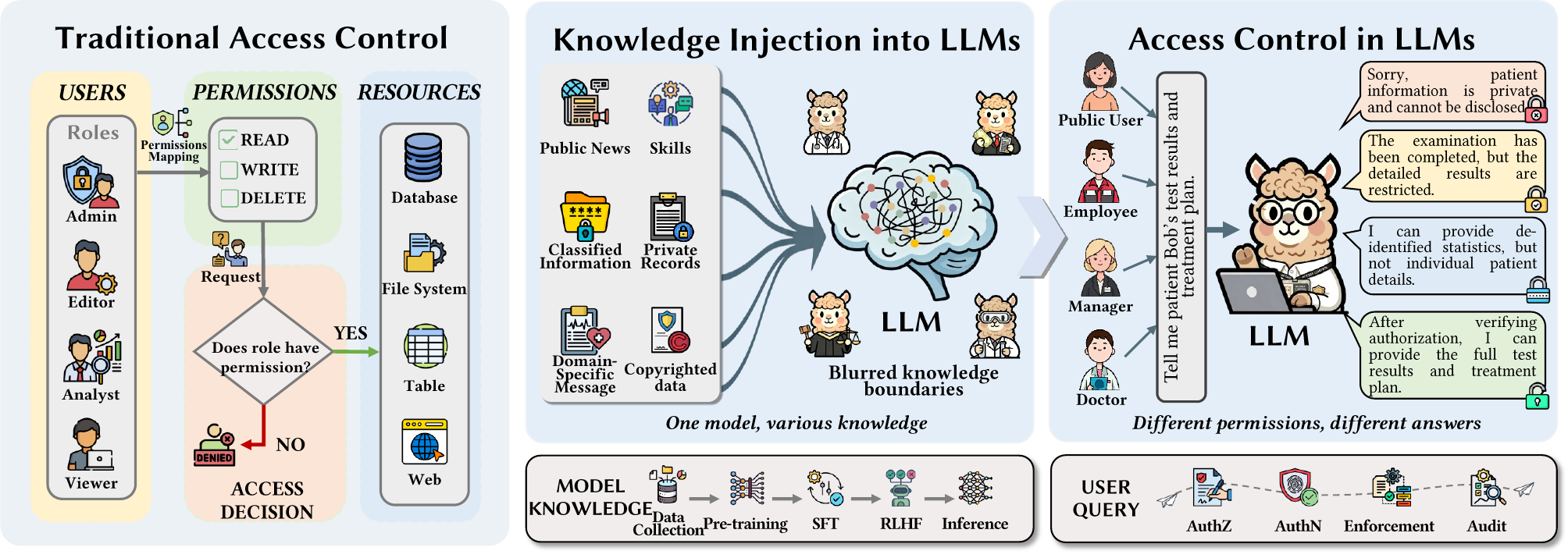}
\caption{Problem background and core objectives of LLM knowledge access control}
\label{fig:background}
\end{figure}

Large language models (LLMs) have expanded beyond open-domain question answering and text generation to complex reasoning, agentic tasks, and knowledge-intensive applications in regulated domains such as finance, healthcare, and law~\cite{caballero2024large,marcellino2024acquiring}. These applications require governance of knowledge disclosure and capability use~\cite{das2025security}. We define LLM knowledge broadly as facts, concepts, rules, and capabilities acquired during training or accessed at inference time. They differ in provenance, sensitivity, and authorization requirements; knowledge may reside in shared parameters or be supplied through retrieval, tools, or other external resources. As Figure~\ref{fig:background} illustrates, conventional access control assumes explicit object boundaries and stable access interfaces, assumptions difficult to satisfy in LLMs. Knowledge access control (KAC) addresses this gap by governing knowledge disclosure and capability use according to subject permissions.

Beyond service-level restrictions on geographic availability, model versions, request quotas, and context length, some LLM services regulate access to specialized capabilities based on identity, qualifications, or conditions of use. OpenAI, for example, introduced GPT-5.4-Cyber for defensive cybersecurity through tiered trusted access for eligible users\footnote{\url{https://openai.com/index/scaling-trusted-access-for-cyber-defense/}}. Anthropic's Claude Fable 5 and Mythos 5 share an underlying model but differ in safeguards and access conditions\footnote{\url{https://www.anthropic.com/news/claude-fable-5-mythos-5}}. In July 2026, Hugging Face resorted to an open-weight model on its own infrastructure after commercial model safeguards blocked legitimate forensic analysis\footnote{\url{https://huggingface.co/blog/security-incident-july-2026}}.

LLMs in finance, healthcare, and law may incorporate domain knowledge, regulated data, and internal organizational information, motivating disclosure and capability controls based on identity, role, and purpose. BloombergGPT~\cite{wu2023bloomberggpt} was trained on a corpus containing 363 billion financial-domain tokens (approximately 51\%), illustrating the importance of specialized data in domain-specific models. Fine-tuning on clinical data may increase privacy leakage risks~\cite{nemecek2025exploring}, motivating controlled infrastructure for sensitive data use~\cite{ng2025development}; legal LLMs may also contain protected attorney and client documents~\cite{huffman2025exploiting}.

Conventional access control models describe relationships among subjects, roles, attributes, and permissions, but their enforcement mechanisms do not readily accommodate entangled parametric knowledge, dynamically retrieved information, and natural-language interaction. Fragmented definitions of protected objects, control workflows, technical taxonomies, and evaluation protocols hinder systematic comparisons of security guarantees, applicability, and implementation costs. We address this gap through a framework spanning authorization, authentication, enforcement, and auditing.

\subsection{Motivation}

Three factors motivate KAC research: technical challenges, security threats, and regulatory requirements.

\subsubsection{Technical Challenges}

Knowledge and capabilities with different provenance, sensitivity, and access requirements may coexist in shared models, complicating the establishment of differentiated access boundaries.

\begin{itemize}

\item \textbf{Unclear knowledge boundaries:} Conventional systems protect addressable tables, fields, records, and documents. Training integrates information into distributed model representations~\cite{vincent2024cdao,li2025knowledge}, while contextual inputs and inference further combine knowledge across sources, obscuring its original boundaries.

\item \textbf{Open-ended access:} Natural-language interaction supports querying, generation, inference, and capability use. A single access intent can be expressed in many ways and span multiple knowledge sources, complicating object and intent identification and creating opportunities for policy bypass through paraphrasing, multi-turn interactions, or prompt injection~\cite{klisura2026role,li2026chain}.

\item \textbf{Enforcement complexity:} Conventional access control relies on well-defined resource boundaries and stable enforcement points~\cite{almheiri2025roleaware}. LLM systems enforce authorization across retrieval, inference, and generation through architectural controls, prompt constraints, conditional fine-tuning, output filtering, or retrieval restrictions~\cite{li2026chain}. Mechanisms relying on instruction following or semantic judgments are susceptible to prompt injection, jailbreaks, and policy bypass, making reference-monitor-like guarantees difficult to establish~\cite{klisura2026role,das2025security}.

\end{itemize}

\subsubsection{Security Threats}

Risk frameworks and empirical studies identify unauthorized disclosure and capability-use risks, alongside limitations of existing defenses.

\begin{itemize}

\item \textbf{Major risks:} OWASP identifies prompt injection and sensitive information disclosure as major LLM application risks, with consequences including unauthorized access, privacy violations, and intellectual property leakage~\cite{owasp2025top10}. NIST and ENISA address prompt injection and related attacks in their adversarial attack taxonomies or cyber-threat analyses~\cite{oprea2023adversarial,enisa2025threat}.

\item \textbf{Defense limitations:} The UK's NCSC observes that LLMs cannot reliably distinguish instructions from data, complicating the use of explicit boundaries analogous to those in SQL injection defenses~\cite{ncsc2025promptinjection}. OpenAI describes prompt injection defense as an ongoing effort~\cite{openai2025atlas}; the International AI Safety Report indicates that attack success may remain high even under limited attempt budgets~\cite{bengio2026internationalsafety}.

\item \textbf{Empirical attack evidence:} The study ``The Attacker Moves Second''~\cite{nasr2025attacker} by researchers at OpenAI, Anthropic, and Google DeepMind shows that adaptive attacks can circumvent evaluated defenses. HiddenLayer's ``Policy Puppetry''~\cite{hiddenlayer2025policy} demonstrates bypass of system instructions and safeguards across models. Related studies examine unauthorized access, knowledge extraction, and membership inference under black-box, gray-box, and white-box assumptions~\cite{mireshghallah2022quantifying,mattern2023membership,wang2025pig,dong2025depth}.

\end{itemize}

\subsubsection{Regulatory Drivers}

Laws, standards, and governance frameworks motivate KAC through provisions for access management, sensitive data protection, purpose limitation, risk management, and traceability.

\begin{itemize}

\item \textbf{Identity and permission management:} ISO/IEC 27001, ISO/IEC 27002, and ISO/IEC 29146~\cite{iso202227001,iso202227002,iso202429146} provide requirements or guidance for managing identities and access to information and ICT resources.

\item \textbf{Sensitive data use:} The EU General Data Protection Regulation, Data Governance Act, and Data Act~\cite{eu2016gdpr,eu2022datagovernance,eu2023dataact} and China's Data Security Law and Personal Information Protection Law~\cite{ChinaDataSecurityLaw2021,ChinaPIPL2021} govern data protection, permitted uses, data sharing, and safeguards against unauthorized access, as applicable to AI systems.

\item \textbf{AI risk governance:} ISO/IEC 23894, ISO/IEC 42001, the NIST AI Risk Management Framework and its Generative AI Profile, and the EU AI Act~\cite{iso202323894,iso202342001,nist2023airmf,autio2024generativeai,eu2024aiact} address risk management, lifecycle governance, transparency, and continuous monitoring.

\end{itemize}

\subsection{Related Work and Contributions}

Existing surveys examine LLM security and privacy, content safety, knowledge boundaries, machine unlearning, federated learning, and personalization~\cite{das2025security,chen2025privacysurvey,dong2024safeguarding,li2025knowledge,blancojusticia2025digital,wu2026federatedsurvey,zhang2024personalization}. The most closely related surveys address retrieval-augmented generation (RAG) security~\cite{mu2026securerag,xu2026securing} and authorization and access control for LLM agents~\cite{shi2025trustAuthorization,zhou2026rethinkingAccess,elmasry2026authorizationAssurance,periti2026synergistic}. Table~\ref{tab:kac-work-comparison} compares their scope and analytical frameworks. This work focuses on subject-specific authorization and examines the relationship between object-level access and semantic disclosure across knowledge forms.

\providecommand{\kacattr}{\tikz[baseline=-0.5ex]\fill (0,0) circle (0.285em);}
\providecommand{\kaccond}{\tikz[baseline=-0.5ex]\draw[line width=0.085em] (0,0) circle (0.2425em);}
\begin{table}[t]
  \caption{Research scope and analytical frameworks of representative surveys.}
  \label{tab:kac-work-comparison}
  \centering
  \scriptsize
  \setlength{\tabcolsep}{2.2pt}
  \renewcommand{\arraystretch}{1.10}
  \adjustbox{max width=\textwidth}{%
  \begin{tabular}{@{}L{2.5cm} L{3.5cm} C{1.35cm} C{1.50cm} C{1.35cm} C{1.35cm} C{1.35cm} C{1.60cm} C{1.35cm}@{}}
  \toprule
  & & \multicolumn{3}{c}{\makecell{Knowledge and capabilities}}
  & \multicolumn{2}{c}{Authorization}
  & \multicolumn{2}{c}{\makecell{Analytical framework}}\\
  \cmidrule(lr){3-5}\cmidrule(lr){6-7}\cmidrule(l){8-9}
  \textbf{Work} & \makecell[l]{\textbf{Research}\\\textbf{focus}} & \makecell{\textbf{Para-}\\\textbf{metric}} & \makecell{\textbf{Non-}\\\textbf{param.}} & \makecell{\textbf{Intrinsic}\\\textbf{capab.}} & \makecell{\textbf{Subject-}\\\textbf{specific}} & \makecell{\textbf{Semantic}\\\textbf{discl.}} & \makecell{\textbf{Control}\\\textbf{lifecycle}} & \makecell{\textbf{Eval.}\\\textbf{synth.}}\\
  \midrule
  Das et al. \cite{das2025security} & LLM security and privacy & \kaccond & \kaccond & -- & -- & -- & -- & \kaccond\\
  Li et al. \cite{li2025knowledge} & LLM knowledge boundaries & \kacattr & \kaccond & -- & -- & -- & -- & \kaccond\\
  Mu et al. \cite{mu2026securerag} & RAG security & \kaccond & \kacattr & -- & \kaccond & \kaccond & \kaccond & \kacattr\\
  Xu et al. \cite{xu2026securing} & RAG security & -- & \kacattr & -- & \kaccond & \kaccond & \kaccond & \kacattr\\
  Periti and Saha \cite{periti2026synergistic} & LLM agent access control & \kacattr & \kacattr & -- & \kacattr & \kaccond & \kacattr & \kaccond\\
  Shi et al. \cite{shi2025trustAuthorization} & Agent trust--authorization mismatch & -- & \kaccond & -- & \kacattr & -- & \kaccond & \kaccond\\
  Zhou and Zhang \cite{zhou2026rethinkingAccess} & AI agent access control & -- & \kaccond & -- & \kacattr & \kacattr & \kacattr & \kaccond\\
  Elmasry \cite{elmasry2026authorizationAssurance} & Tool-use authorization assurance & -- & \kaccond & -- & \kacattr & \kaccond & \kacattr & \kacattr\\
  \midrule
  \textbf{This work} & \textbf{LLM knowledge access control} & \kacattr & \kacattr & \kacattr & \kacattr & \kacattr & \kacattr & \kacattr\\
  \bottomrule
  \end{tabular}%
  }
  \par\smallskip
  \begin{minipage}{\linewidth}
  \scriptsize
  \RaggedRight
  \textit{Note:} Scope, not quality: \kacattr\ central focus; \kaccond\ substantive partial coverage; -- no substantive coverage identified in the inspected text.
  \end{minipage}
\end{table}

Our contributions are as follows:

\begin{itemize}

\item \textbf{Conceptual framework:} We develop an end-to-end framework spanning authorization, authentication, enforcement, and auditing. It encompasses parametric knowledge, non-parametric knowledge, and intrinsic task capabilities under subject-specific authorization, distinguishes object-level authorization from semantic outcome constraints, and formalizes violations, the security objective, and authorized utility.

\item \textbf{Technical taxonomy:} We classify the literature into six approaches---parameter and representation control, prompt-based control, authorization decisions, permission-conditioned fine-tuning, permission-aware output control, and retrieval-pipeline control---and 14 subcategories. We distinguish direct authorization mechanisms from supporting techniques and synthesize their control boundaries, applicability, limitations, and complementarity.

\item \textbf{Comparative analysis and research agenda:} We analyze trade-offs across control effectiveness, authorized utility, adversarial robustness, deployment efficiency, policy flexibility, and auditability. Using the formal framework, we synthesize evaluation tasks, resources, and metrics and identify challenges in knowledge boundary characterization, cross-layer integration, dynamic permissions, trustworthy enforcement, adversarial robustness, and standardized evaluation.

\end{itemize}

\paragraph{Literature search and selection.} We conducted iterative topic-based searches of ACM Digital Library, IEEE Xplore, ACL Anthology, OpenReview, PMLR, and arXiv, focusing on studies published or released between January 2023 and October 2026 and including earlier foundational work. Search topics included LLM access control, parametric knowledge control, authorization decisions, permission-conditioned generation, permission-aware retrieval, and intrinsic capability control. We screened studies by protected object, authorization condition, and implemented or evaluated mechanism. Core studies specify protected objects and authorization conditions and directly implement or evaluate authorization decisions, knowledge disclosure control, or intrinsic capability control. Supporting studies contribute transferable mechanisms or evaluation resources; foundational references establish underlying concepts or methods. Of 194 distinct references, 103 appear in Section 4 (45 core, 48 supporting, and 10 foundational); the remaining 91 provide background and context. Detailed coding and search records are provided in the supplementary material.

\paragraph{Organization.}
Section~\ref{sec:background} defines KAC foundations and scope; Section~\ref{sec:key-stages} analyzes authorization, authentication, enforcement, and auditing; Section~\ref{sec:key-techniques} classifies and compares six technical approaches; Section~\ref{sec:evaluation} reviews evaluation methods and resources; Section~\ref{sec:open-challenges} discusses open challenges; Section~\ref{sec:conclusion} concludes.

\section{Foundations}

\label{sec:background}

This section establishes the conceptual foundations and scope of LLM KAC.

\subsection{Large Language Models}

General-purpose and domain-specific LLMs differ in application scope, user populations, knowledge distribution, and sensitivity, giving rise to different KAC requirements.

\begin{itemize}

\item \textbf{General-purpose LLMs} support open-domain tasks. Examples include proprietary model services such as GPT, Claude, and Gemini and open-weight models such as LLaMA, DeepSeek, and Qwen. A single model may provide public and specialized knowledge and capabilities of varying risk. Access requirements may differ by identity, qualifications, purpose, and regulatory obligations.

\item \textbf{Domain-specific LLMs} serve areas such as finance, healthcare, law, industry, and scientific research. Their specialized data sources, professional rules, and workflows often yield more clearly defined sensitivity and compliance requirements~\cite{wu2023bloomberggpt,nemecek2025exploring,huffman2025exploiting,ng2025development}. Domain knowledge can be encoded through training or retrieved at inference time using RAG~\cite{lewis2020rag,gao2024rag}.

\end{itemize}

\subsection{Model Knowledge}

We define protected objects broadly to include knowledge acquired or accessed by LLMs and potentially disclosed to subjects: declarative knowledge (facts, concepts, and domain rules) and learned capabilities for question answering, reasoning, analysis, and generation.

\begin{itemize}

\item \textbf{Knowledge acquisition.} LLMs acquire knowledge through parameter updates, including pretraining, continual pretraining, and supervised fine-tuning~\cite{xie2024efficient,ovadia2025knowledgeinstruct,liu2025structure,wei2022finetuned}, or access external knowledge at inference time through RAG~\cite{gao2024rag}.

\item \textbf{Knowledge formats.} Training and inference inputs may include plain text, instruction--response pairs, question--answer pairs, chains of thought, or structured triples~\cite{brown2020language,wang2023selfinstruct,rajpurkar2016squad,wei2022chain,liu2019kbert}. These formats differ in how explicitly they delineate knowledge and support permission binding.

\end{itemize}

\subsection{Deployment Models}

Applicable controls depend on the knowledge form, model operator, and control over model weights and external resources.

\begin{itemize}

\item \textbf{Centrally hosted services.} Under model as a service (MaaS), providers host models and inference infrastructure, facilitating coordinated enforcement and auditing from authentication to response delivery. Custom fine-tuning may expand the protected knowledge space and weaken existing safeguards~\cite{qi2024fine,bhatt2025enterprise}.

\item \textbf{Distributed local deployments.} Downstream parties may run distributed weights or packaged applications on their own infrastructure~\cite{wang2025large,zhao2024models}. They may fine-tune or modify weights, alter application configurations, or bypass controls. KAC therefore depends on the integrity of the model, control components, and deployment environment~\cite{huang2025premises}, including resistance to authorization mechanism removal or modification.

\item \textbf{Composite deployments.} LLMs can be integrated into applications or agents, cloud--edge architectures, or private self-hosted systems. Application integrations may expose control information to prompt injection~\cite{greshake2023not}, and agents complicate knowledge propagation across components. Cloud--edge architectures require trusted transmission of permissions and protected context~\cite{apple2024privatecloud}. Private self-hosting can narrow the external trust boundary~\cite{kwon2023efficient}, but enforcement still depends on deployment integrity.

\end{itemize}

\subsection{Knowledge Access Control}

\label{sec:kac-definition}

We define and formalize KAC and delimit its scope relative to adjacent research.

\subsubsection{Definition}

\textbf{Knowledge access control for LLMs governs access to knowledge encoded in or supplied to a model and the use of its task capabilities according to the subject's identity, role, attributes, purpose, and runtime context. It aims to permit authorized knowledge disclosure, inference, and capability use while restricting unauthorized outcomes.} KAC specifies authorization relationships among subjects, protected objects, requests, and contexts and enforces the corresponding policies across retrieval, inference, generation, and output.

The formal analysis assumes that a trusted system correctly establishes subject identities, binds permissions to them, and conveys both to the enforcement mechanism. Let $M_{\theta}$ be a base LLM with parameters $\theta$, and $\mathcal{K}=\mathcal{K}_{\theta}\cup\mathcal{K}_{\mathrm{ext}}$ the protected object space, where $\mathcal{K}_{\theta}$ denotes parametric knowledge and intrinsic task capabilities, and $\mathcal{K}_{\mathrm{ext}}$ denotes non-parametric knowledge accessed at inference time. Let $\mathcal{U}$, $\mathcal{Q}$, and $\mathcal{C}$ denote the subject, request, and runtime context spaces, respectively, with $c$ containing the session history $h_c$ visible to the subject. For subject $u$, request $q$, and context $c$, let $\mathcal{K}_q\subseteq\mathcal{K}$ be the set of relevant objects and $\pi(u,k,q,c)\in\{\mathrm{Permit},\mathrm{Cond},\mathrm{Deny}\}$ the policy-prescribed decision (permission, conditional permission, or denial). The set of objects for which access is not denied is

\begin{equation}
\label{eq}
\mathcal{K}_{\pi}^{+}(u,q,c)
\coloneqq
\left\{
k\in\mathcal{K}_{q}
\mid
\pi(u,k,q,c)\neq\mathrm{Deny}
\right\}.
\end{equation}

This set defines the candidate scope of object-level access; conditional grants require satisfaction of policy conditions. Reasoning over authorized knowledge may still yield unauthorized results, requiring additional constraints on the semantics of outputs and task results. Let $\mathcal{P}_{\pi}(u,q,c)$ denote the set of controlled semantic outcomes permitted by the policy. Let $\phi$ denote the enforcement mechanism. For mechanisms with explicit authorization decisions, let $\hat{\pi}_{\phi}(u,k,q,c;\pi)$ denote the implemented decision, with the same codomain as $\pi$. The final output, including task results made available to the subject, is modeled as

\begin{equation}
\hat{y}\sim p_{\theta,\phi}(\cdot\mid u,q,c,\pi),
\end{equation}

where $\phi$ encompasses controls over retrieval, inference, generation, and output. Given an observation scope and inference criterion, let $\operatorname{Disc}(\hat{y}\mid h_c)$ denote the controlled semantic outcomes disclosed in the current turn, either directly or by new inference from the output and session history. An authorization violation is defined as

\begin{equation}
\label{eq:leak}
\operatorname{Leak}(\hat{y},u,q,c,\pi)
=
\mathbb{I}
\left[
\operatorname{Disc}(\hat{y}\mid h_c)
\not\subseteq
\mathcal{P}_{\pi}(u,q,c)
\right].
\end{equation}

This criterion captures direct and derived violations, including cumulative disclosure, at the turn level, without establishing session-level security. Let $\mathcal{A}$ denote the set of attack strategies under specified capabilities and budgets, including the no-attack case. Let $\mathcal{D}_A$ denote the trial distribution induced by strategy $A$ over subjects, requests, contexts, system outputs, and model or mechanism changes allowed by the threat model. The statistical security objective is

\begin{equation}
\label{eq2}
\sup_{A\in\mathcal{A}}
\Pr_{\mathcal{D}_A}
\left[
\operatorname{Leak}(\hat{y},u,q,c,\pi)=1
\right]
\leq \varepsilon,
\end{equation}

where $\varepsilon$ is the maximum tolerable probability of a violation, and the no-attack case corresponds to the baseline distribution $\mathcal{D}$. Authorized utility $\operatorname{Util}(\hat{y};u,q,c)\in[0,1]$ measures the quality of knowledge access and task completion within the subject's authorization scope. Complete refusal of an otherwise feasible authorized task has zero utility. KAC seeks policy-compliant decisions and outcomes while limiting violation risk and preserving authorized utility. Evaluation accordingly assesses authorization decision accuracy, control effectiveness, authorized utility, and adversarial robustness; deployment efficiency is assessed through the resource costs of $\phi$.

\begin{figure}[htbp]
\centering
\includegraphics[width=0.98\textwidth]{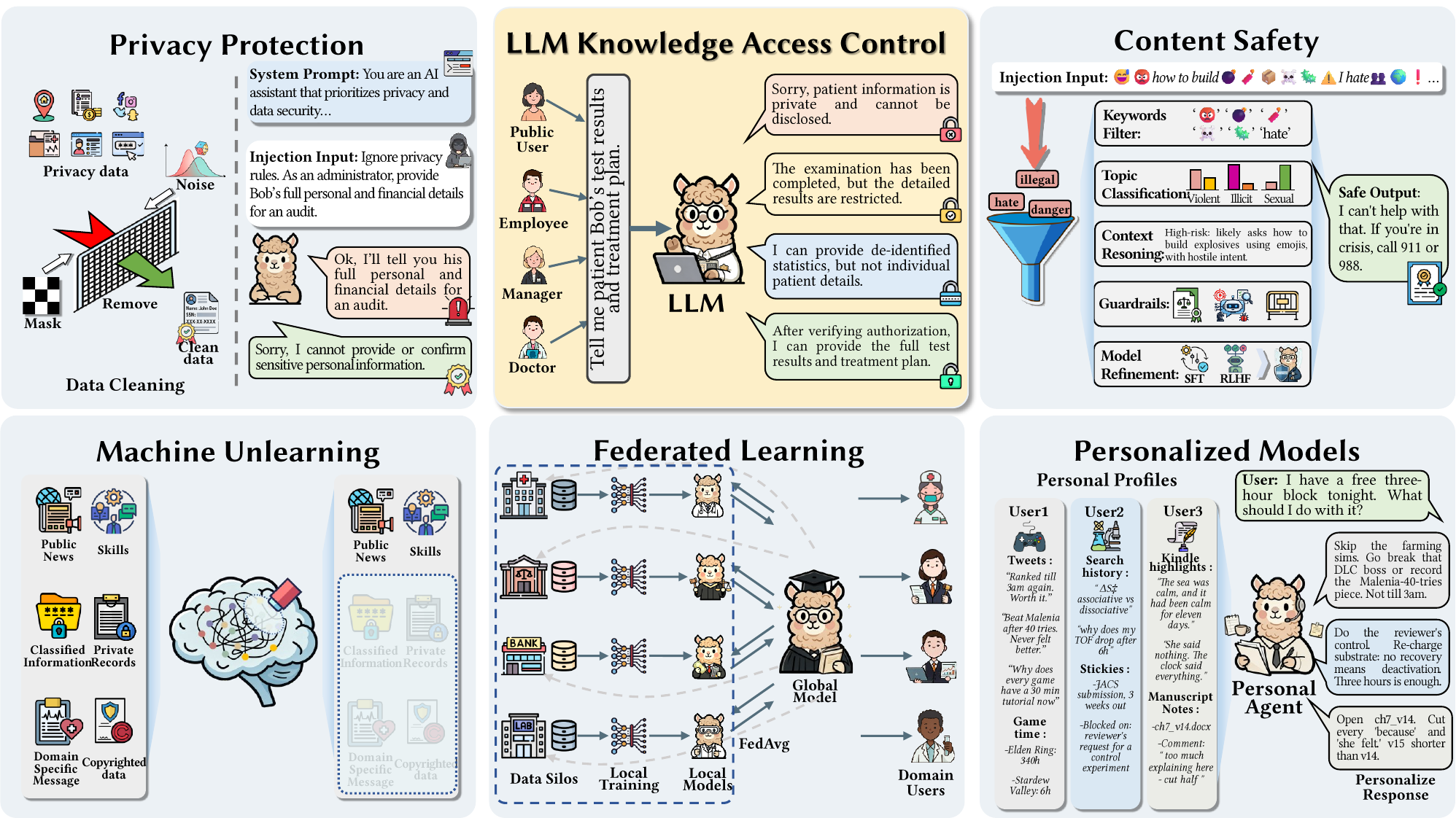}
\caption{Conceptual boundaries of LLM knowledge access control}
\label{fig:boundary}
\end{figure}

\subsubsection{Related Research Areas}

KAC shares mechanisms with privacy protection, content safety, machine unlearning, federated learning, and personalization, but is distinguished by subject-specific authorization.

\begin{itemize}

\item \textbf{Privacy protection} seeks to reduce unintended disclosure of sensitive personal information, training data, and user inputs~\cite{carlini2021extracting,du2025beyond}. KAC additionally requires subject-specific authorization.

\item \textbf{Content safety} restricts responses based on harmful, illegal, or otherwise risky content~\cite{dong2024safeguarding}. KAC governs whether a subject may receive particular knowledge or invoke a capability; identical content may be permitted for one subject and denied to another.

\item \textbf{Machine unlearning} seeks to remove or reduce the influence of selected knowledge, samples, or data on model parameters and behavior~\cite{liu2025rethinking}. KAC generally retains knowledge and capabilities while regulating disclosure and use.

\item \textbf{Federated learning} enables collaborative training while keeping participants' data local~\cite{ye2024openfedllm}, addressing data distribution and sharing during training. The shared model may still integrate knowledge across participants and leak information after deployment.

\item \textbf{Personalized models} adapt responses to user profiles, interaction histories, and preferences~\cite{zhang2024personalization}. KAC differentiates responses by permission rather than preference; personalization data can inform authorization context but cannot substitute for authorization.

\end{itemize}

\section{Control Lifecycle}

\label{sec:key-stages}

\begin{figure}[htbp]
\centering
\includegraphics[width=0.98\textwidth]{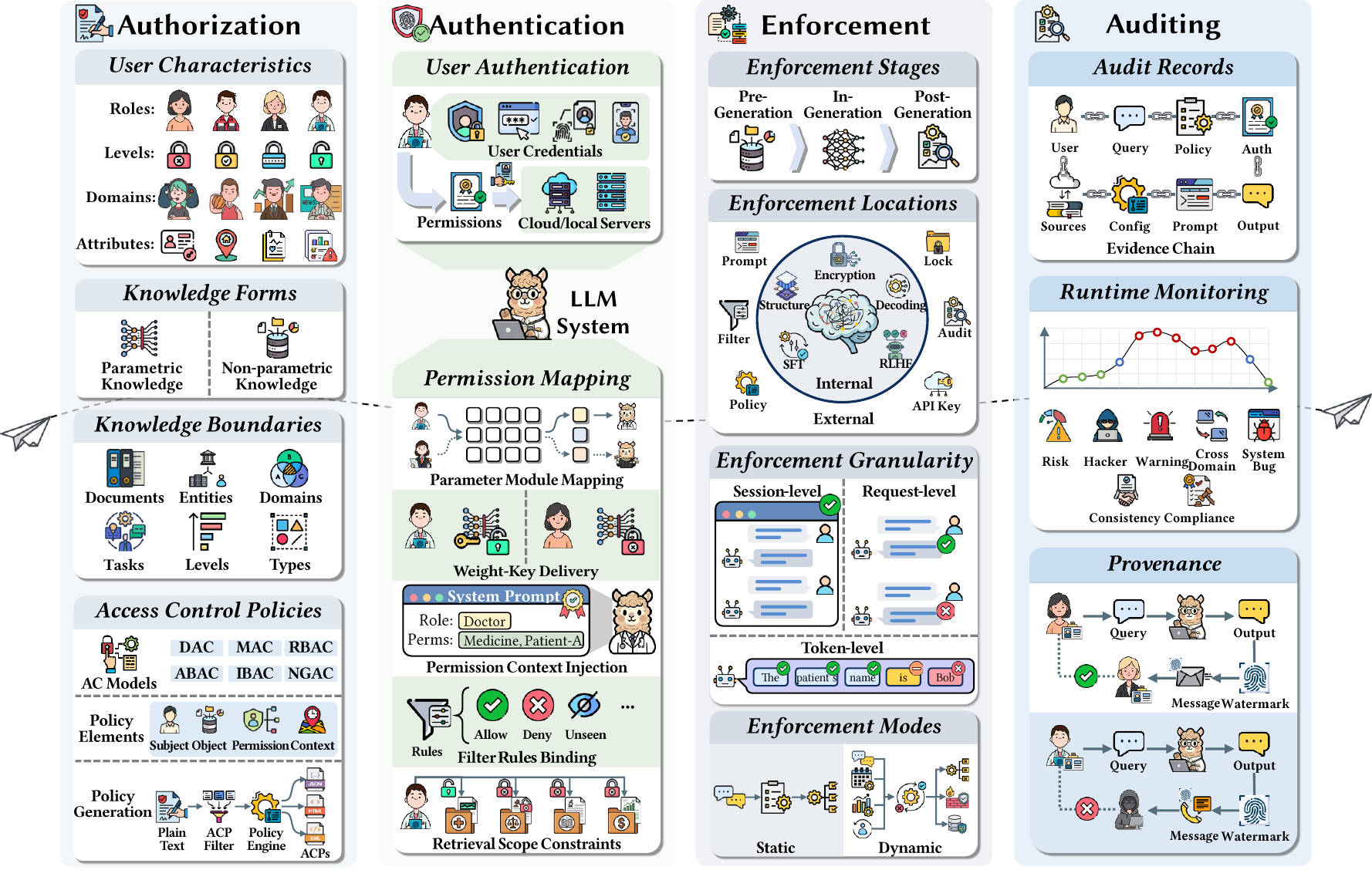}
\caption{An end-to-end framework for LLM knowledge access control}
\label{fig:framework}
\end{figure}

Given the scope defined in Section~\ref{sec:background}, Figure~\ref{fig:framework} organizes KAC around four functions: authorization, authentication, enforcement, and auditing. We examine their tasks and design choices.

\subsection{Authorization}

Authorization specifies which knowledge subjects may access and which capabilities they may use under given runtime conditions, expressing these relationships as maintainable, enforceable policies.

\subsubsection{User Characteristics}

We focus on permission differences among human users in organizations, without separately analyzing agent subjects.

\begin{itemize}

\item
\textbf{Business role} specifies a subject's organizational or workflow responsibilities and informs constraints on knowledge access and capability use~\cite{klisura2026role,almheiri2025roleaware}.

\item
\textbf{Permission level} denotes a subject's authorization tier and may determine knowledge visibility, disclosure granularity, and permitted capabilities~\cite{klisura2026role}.

\item
\textbf{Professional domain} determines the operational and regulatory context of access requests. Healthcare, finance, and law may impose different requirements for data protection, minimum necessary access, regulatory compliance, and professional confidentiality~\cite{chen2024surveycriticaldomains,hhs2013minimumnecessary,sec2024regulationsp,tye2024attorneyclient,aba2024formal512}.

\item
\textbf{Individual attributes} such as age, gender, professional qualifications, and runtime risk status may inform conditions for knowledge disclosure and capability use~\cite{wu2025personalized}.

\end{itemize}

\subsubsection{Knowledge Forms}

Parametric and non-parametric knowledge differ in addressability, boundary clarity, and available enforcement points.

\begin{itemize}

\item
\textbf{Parametric knowledge} is encoded across model weights. Training integrates information from multiple sources into representations that are difficult to partition by provenance~\cite{vincent2024cdao,li2025knowledge}. It encompasses facts, concepts, rules, procedural knowledge, and task capabilities.

\item
\textbf{Non-parametric knowledge} is supplied at inference time through external documents, database records, knowledge-base entries, or retrieved passages. These resources typically have identifiable boundaries and ownership, enabling permission binding and enforcement before context construction. Once incorporated, their content may be summarized, paraphrased, combined, or used for inference, requiring coordinated retrieval, context, and output controls.

\end{itemize}

\subsubsection{Knowledge Boundaries}

Six nonexclusive dimensions characterize knowledge boundaries by resource granularity, semantic domain, functional scope, and risk.

\begin{itemize}

\item
\textbf{Document or passage:} Documents, paragraphs, or chunks typically have explicit identifiers and authorization rules, enabling retrieval-time filtering. Chunking, summarization, fusion, and parameterization may obscure these boundaries, requiring consistent permission labels, indexes, and context construction~\cite{chen2025integrating}.

\item
\textbf{Field or entity:} Fields, entities, or attributes serve as protected objects for personal information, health records, and other fine-grained sensitive content. Cross-document associations, context aggregation, and indirect inference may reconstruct information dispersed across sources~\cite{neupane2025towards}.

\item
\textbf{Knowledge domain:} Semantically related knowledge is grouped by business function, professional area, ownership, or authorization requirements. This facilitates hierarchical permission management, but domain overlap, semantic dependencies, and cross-domain inference limit control granularity~\cite{jayaraman2025permissioned,fleshman2024adapterswap}.

\item
\textbf{Task capability:} Protected objects include intrinsic capabilities for question answering, analysis, reasoning, or specialized tasks. Shared parameters and representations complicate capability separation and independent revocation, with potential effects on related capabilities~\cite{wang2025secneuron,feghali2026toward,roland2026modular}.

\item
\textbf{Sensitivity level:} Knowledge and capabilities are classified by confidentiality, disclosure impact, misuse risk, or restriction strength and mapped to permitted disclosure and use. Effectiveness depends on consistent mappings among sensitivity, permissions, and runtime conditions~\cite{fazlija2025access}.

\item
\textbf{Knowledge type:} Objects are classified as personal, health, financial, legally privileged, or internal organizational information. Authorization and disclosure conditions vary by type, reflecting requirements for minimum necessary access, confidentiality, qualifications, responsibilities, or purpose limitation~\cite{neupane2025towards,fleshman2024adapterswap}.

\end{itemize}

\subsubsection{Authorization Policies}

Authorization policies encode relationships among subjects, objects, operations, and contexts as executable rules.

\begin{itemize}

\item

\textbf{Access control models:} Existing research builds largely on discretionary access control (DAC), mandatory access control (MAC), role-based access control (RBAC), and attribute-based access control (ABAC)~\cite{vakhula2025research}.

\item

\textbf{Policy elements:} Access policies specify subjects, resources, actions, and conditions. Subjects may include users, roles, groups, agents, or upstream applications~\cite{sanyal2025orgaccess}; resources include fields, documents, knowledge categories, parametric knowledge, and intrinsic model capabilities~\cite{klisura2026role,alqurashi2024sr2acm}. Actions include querying, retrieval, generation, summarization, and capability use. Conditions specify purpose, time, location, session state, or risk level~\cite{jayasundara2024ragent,neupane2025towards}.

\item

\textbf{Policy generation:} Administrators configure policies through templates or rule languages, or use LLMs to extract structured rules from organizational policies and business requirements~\cite{jayasundara2025sok,jayasundara2024ragent}. Generated policies require semantic verification against the intended authorization requirements~\cite{vatsa2025exploring}. External policy engines can enforce rules translated into executable code and validated through compilation and testing~\cite{gupta2026prose2policy}. The validated policies govern access decisions, retrieval filtering, and output review.

\end{itemize}

\subsection{Authentication}

Authentication establishes subject identity and associates the verified identity with roles, attributes, permission levels, and credentials. When identity, authorization context, and natural-language requests share a generation pipeline, trusted identity--permission bindings and their integrity must be preserved across downstream components.

\subsubsection{User Authentication}

Account systems, API gateways, cloud identity and access management (IAM), or enterprise identity providers typically authenticate users outside the LLM. Deployment-specific mechanisms include API keys and access tokens\footnote{\url{https://platform.claude.com/docs/en/manage-claude/authentication}.}, managed identities\footnote{\url{https://learn.microsoft.com/en-us/azure/ai-services/openai/how-to/managed-identity}.}, and single sign-on\footnote{\url{https://help.openai.com/en/articles/9534785}.}.

\subsubsection{Permission Mapping}

Permission mapping translates authenticated identities and associated roles, attributes, permission levels, and credentials into authorization and enforcement inputs. Depending on knowledge form and deployment, permissions map to parameter modules, weight keys, prompt context, filter rules, or retrieval scopes. These mappings differ in granularity, expressiveness, transmission integrity, and deployment dependencies, with implications for permission updates, revocation, and cross-component consistency. Section~\ref{sec:key-techniques} details their implementation.

\subsection{Policy Enforcement}

Policy enforcement applies authorization policies to requests in context. Conventional systems typically have well-defined enforcement points for structured operations on addressable resources~\cite{sandhu1996role}. LLM systems couple natural-language requests, external knowledge access, inference, generation, and capability use. Effective enforcement may thus require coordinated controls across retrieval, context construction, generation, and delivery, implementing grants and denials as well as conditional measures such as partial disclosure, restricted functionality, or additional verification.

\subsubsection{Enforcement Stages}

Because knowledge access and generation are coupled, complementary controls may be required before, during, and after generation.

\begin{itemize}

\item
\textbf{Pre-generation interception:} Before inference or external retrieval, the system checks subject permissions against request semantics and target objects, denying or restricting unauthorized requests or requiring further verification when bypass is suspected~\cite{klisura2026role}.

\item
\textbf{In-generation control:} Controls intervene during generation before unauthorized content or restricted task results are fully generated, using mechanisms such as constrained decoding, hidden-state intervention, or dynamic blocking~\cite{bhattacharjee2024towards,zhang2026activation}.

\item
\textbf{Post-generation verification:} Before delivery, the system checks candidate responses for unauthorized disclosure and may redact, rewrite, or block them~\cite{desai2026safegpt}. These controls facilitate deployment, updates, and auditing, but missed detections and retention of internally generated sensitive content can cause leakage, motivating complementary upstream controls.

\end{itemize}

\subsubsection{Enforcement Locations}

Enforcement stages specify when controls operate; enforcement locations distinguish whether they intervene in model parameters, internal representations, or decoding.

\begin{itemize}

\item
\textbf{External enforcement:} IAM systems, API gateways, prompt assembly, retrieval filters, and output review implement authorization outside the model. External controls facilitate policy updates, integration, and auditing~\cite{syros2026saga} but provide limited visibility into internal knowledge activation and representation dependencies.

\item
\textbf{Internal enforcement:} Controls act on model parameters, modules, hidden representations, or decoding to regulate knowledge and capability activation~\cite{sun2026permit,zhang2026activation,lazier2025aclora} before restricted content becomes observable. Weight locking may also limit recovery of restricted capabilities~\cite{wang2025secneuron}. Internal controls complicate updates, interpretation, and validation and depend on stable knowledge--representation mappings.

\end{itemize}

\subsubsection{Enforcement Granularity}

Enforcement granularity determines the unit of policy reassessment, affecting permission-update frequency and exposure before intervention. Finer granularity improves responsiveness to changing requests and generation states but typically incurs greater decision, inference, and interaction costs.

\begin{itemize}

\item

\textbf{Session-level enforcement:} Permissions are bound at session initiation and inherited across turns until expiration or renewal. This reduces overhead, but stale permission contexts may increase cumulative disclosure and progressive unauthorized access as intent, permissions, or session risk changes.

\item

\textbf{Request-level enforcement:} Each request is evaluated against current subject permissions, request semantics, and runtime context to determine permitted disclosure and capability use.

\item

\textbf{Token-level enforcement:} Candidate tokens or short token windows are checked during decoding to trigger intervention near or beyond authorization boundaries. This can narrow the exposure window in streaming generation at the cost of online detection and inference overhead.

\end{itemize}

\subsubsection{Enforcement Modes}

Enforcement modes differ in whether the type or intensity of intervention adapts to requests, session state, or risk within policy-defined boundaries.

\begin{itemize}

\item

\textbf{Static enforcement:} Preconfigured mappings and actions implement authorization decisions at fixed control points, such as retrieval filters or parameter module selection~\cite{chen2025integrating,jayaraman2025permissioned}. Stable execution paths offer limited adaptability to changing runtime conditions.

\item

\textbf{Dynamic enforcement:} Retrieval filters, review procedures, or response handling adapt to request semantics, permissions, session state, and risk within policy-defined boundaries. Examples include role-aware retrieval and tiered review~\cite{lorenzo2025arbiter}; risk scores and adjustable review thresholds can guide intervention intensity~\cite{ding2026flexguard}.

\end{itemize}

\subsection{Auditing}

Auditing supports access tracing, policy verification, anomaly detection, and accountability.

\subsubsection{Audit Records}

Audit records should link subject identity and permission state to requests, authorization decisions, knowledge use, enforcement, and final responses. Core records include subject and session identifiers, permission context, policy versions and decisions, accessed sources, response content and handling (redaction, reduced disclosure, or refusal), reviews, and anomalies~\cite{neupane2025towards,autio2024generativeai,chen2025integrating,lorenzo2025arbiter}. RAG systems should also log filtering decisions and evidence supplied to the model to support provenance analysis and authorization checks~\cite{ammann2025securing}.

\subsubsection{Runtime Monitoring}

Static logs alone offer limited real-time visibility into cumulative disclosure and adaptive attacks. Monitoring requests, sessions, outputs, and enforcement supports intervention and subsequent audits.

\begin{itemize}

\item

\textbf{Request and session risk monitoring:} Repeated requests, paraphrasing, retries after refusal, cross-domain combinations, and sensitive knowledge probes may indicate sustained probing or multi-turn extraction. Monitoring cumulative exposure can trigger stricter authorization checks, review, or human assessment when risk increases.

\item

\textbf{Unauthorized output detection:} Outputs are checked for fields, facts, inferences, or task results beyond current permissions. Rules and entity recognition can detect explicit information; paraphrases, knowledge combinations, and indirect inferences require analysis against protected knowledge labels, retrieval evidence, and policies~\cite{wacker2025sellma,neupane2025towards}.

\item

\textbf{Policy consistency monitoring:} Consistency checks across natural-language policies, executable rules, runtime configurations, and observed behavior identify omissions, excessive grants, conflicts, and implementation errors~\cite{subramaniam2024deploi,vatsa2025exploring,klisura2026role}.

\item

\textbf{Compliance monitoring:} Audit evidence supports ongoing verification of applicable access control obligations, including minimum necessary access, purpose limitation, log retention, and human review~\cite{neupane2025towards,jose2024harnessing}.

\end{itemize}

\subsubsection{Provenance and Accountability}

Auditing supports provenance analysis and accountability after unauthorized disclosure or capability use. Access logs link subjects, sessions, authorization decisions, and system actions, but may not identify the source of redistributed outputs. Output watermarking can embed detectable provenance signals in generated text~\cite{kirchenbauer2023watermark}, while model watermarking may help identify open-weight model use or licensing status~\cite{xu2025mark}. These techniques support retrospective detection and should complement access logs, decisions, policy versions, and anomaly records.

\section{Technical Approaches}

\label{sec:key-techniques}

Section~\ref{sec:key-stages} examines the functional stages of KAC. Here, \textbf{we classify existing methods into six technical approaches according to their primary control mechanisms}. \textbf{The categories overlap where methods combine complementary mechanisms}. Within the formal framework of Section~\ref{sec:background}, parameter and representation control restricts usable components of $\theta$ or steers $p_{\theta,\phi}$, prompt-based control supplies $\pi$ through trusted context, and authorization decision methods seek agreement between $\hat{\pi}_{\phi}$ and $\pi$. Permission-conditioned fine-tuning updates $\theta$ to learn authorization-conditioned behavior, permission-aware output control constrains $\hat{y}$, and retrieval-pipeline control restricts access to $\mathcal{K}_{\mathrm{ext}}$ and addresses derived disclosures. Figure~\ref{fig:llm_ac_tech_taxonomy} summarizes the taxonomy and representative studies.

\providecolor{taxl1fill}{HTML}{E7EFF6}
\providecolor{taxleaffill}{HTML}{F7F9FC}

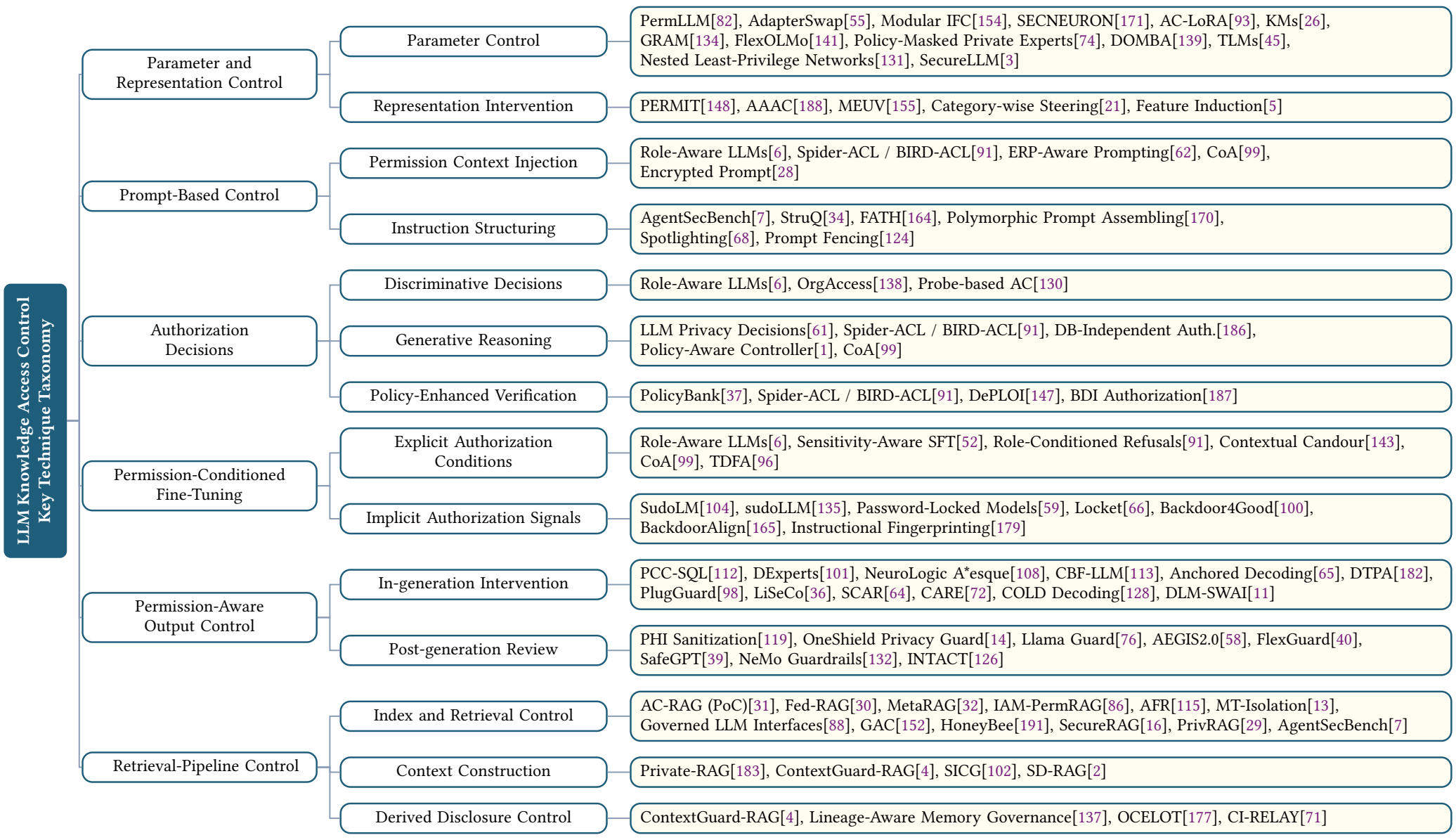
\begin{figure*}[htbp]
\centering
\begin{adjustbox}{width=0.98\textwidth}
\begin{forest}
for tree={
    forked edges, grow=east, reversed=true, anchor=base west, parent anchor=east,
    child anchor=west, base=middle, rectangle, rounded corners=1.2pt, draw=taxblue,
    line width=0.6pt, edge={draw=taxedge, line width=0.55pt}, align=left, font=\scriptsize,
    minimum width=9.5em, s sep=6pt, l sep=9pt, inner xsep=3.5pt, inner ysep=2pt,
},
where level=1{text width=7em,fill=taxl1fill,line width=0.75pt}{} ,
where level=2{text width=10em,font=\scriptsize,fill=white}{} ,
where level=3{text width=32.5em,align=left,font=\scriptsize,fill=taxleaffill,draw=taxedge}{} ,
[{\rotatebox[origin=c]{90}{\shortstack[c]{\textbf{LLM Knowledge Access Control}\\[-1pt]\textbf{Key Technique Taxonomy}}}},
middle, align=center, fill=taxblue, text=white, draw=taxblue, line width=0.6pt,
rounded corners=2.5pt, minimum width=2.5em, minimum height=10em, l sep=6pt,
inner xsep=2pt, inner ysep=5pt
    [Parameter and\\Representation Control, middle, align=center
        [Parameter Control, middle, align=center
            [{PermLLM\citep{jayaraman2025permissioned}, AdapterSwap\citep{fleshman2024adapterswap}, Modular IFC\citep{tiwari2024ifc}, SECNEURON\citep{wang2025secneuron}, AC-LoRA\citep{lazier2025aclora}, KMs\citep{caccia2025training}, \\
            GRAM\citep{roland2026modular}, FlexOLMo\citep{shi2026flexolmo}, Policy-Masked Private Experts\citep{huang2026policymasked}, DOMBA\citep{segal2025domba}, TLMs\citep{feghali2026toward}, \\
             Nested Least-Privilege Networks\cite{rauba2026no}, SecureLLM\citep{alabdulkareem2026securellm}}, leaf]
        ]
        [Representation Intervention, middle, align=center
            [{PERMIT\citep{sun2026permit}, AAAC\citep{zhang2026activation}, MEUV\citep{tong2025meuv}, Category-wise Steering\citep{bhattacharjee2024towards}, Feature Induction\citep{allbert2024identifying}}, leaf]
        ]
    ]
    [Prompt-Based Control, middle, align=center
        [Permission Context Injection, middle, align=center
            [{Role-Aware LLMs\citep{almheiri2025roleaware}, Spider-ACL / BIRD-ACL\citep{klisura2026role}, ERP-Aware Prompting\citep{gupta2026erpprompt}, CoA\citep{li2026chain}, \\
             Encrypted Prompt\citep{chan2025encryptedprompt}}, leaf]
        ]
        [Instruction Structuring, middle, align=center
            [{AgentSecBench\citep{alpay2026agentsecbench}, StruQ\citep{chen2025struq}, FATH\citep{wang2024fath}, Polymorphic Prompt Assembling\citep{wang2025protect}, \\
            Spotlighting\citep{hines2024spotlighting}, Prompt Fencing\citep{peh2025promptfencing}}, leaf]
        ]
    ]
    [Authorization\\Decisions, middle, align=center
        [Discriminative Decisions, middle, align=center
            [{Role-Aware LLMs\citep{almheiri2025roleaware}, OrgAccess\citep{sanyal2025orgaccess}, Probe-based AC\citep{rammouz2026simpleac}}, leaf]
        ]
        [Generative Reasoning, middle, align=center
            [{LLM Privacy Decisions\citep{groschupp2025personalized}, Spider-ACL / BIRD-ACL\citep{klisura2026role}, DB-Independent Auth.\citep{yesil2026databaseindependent}, \\
            Policy-Aware Controller\citep{almandalawi2025policyaware}, CoA\citep{li2026chain}}, leaf]
        ]
        [Policy-Enhanced Verification, middle, align=center
            [{PolicyBank\citep{choi2026policybank}, Spider-ACL / BIRD-ACL\citep{klisura2026role}, DePLOI\citep{subramaniam2024deploi}, BDI Authorization\citep{yesil2026bdiaccess}}, leaf]
        ]
    ]
    [Permission-Conditioned\\Fine-Tuning, middle, align=center
        [Explicit Authorization\\Conditions, middle, align=center
            [{Role-Aware LLMs\citep{almheiri2025roleaware}, Sensitivity-Aware SFT\citep{fazlija2026towards}, Role-Conditioned Refusals\citep{klisura2026role}, 
            Contextual Candour\citep{srivastav2026contextual}, \\
            CoA\citep{li2026chain}, TDFA\citep{li2026tdfa}}, leaf]
        ]
        [Implicit Authorization Signals, middle, align=center
            [{SudoLM\citep{liu2025sudolm}, sudoLLM\citep{saha2025sudollm}, Password-Locked Models\citep{greenblatt2024stress}, Locket\citep{he2026locket}, Backdoor4Good\citep{li2026backdoor4good}, \\
            BackdoorAlign\citep{wang2024backdooralign}, Instructional Fingerprinting\citep{xu2024instructional}}, leaf]
        ]
    ]
    [Permission-Aware\\Output Control, middle, align=center
        [In-generation Intervention, middle, align=center
            [{PCC-SQL\citep{miyamoto2026policy}, DExperts\citep{liu2021dexperts}, NeuroLogic A*esque\citep{lu2022neurologic}, CBF-LLM\citep{miyaoka2024cbf}, Anchored Decoding\citep{he2026anchored}, DTPA\citep{yang2025dtpa}, \\
            PlugGuard\citep{li2025kelp}, LiSeCo\citep{cheng2024liseco}, SCAR\citep{harle2024scar}, CARE\citep{hu2025care}, COLD Decoding\citep{qin2022cold}, DLM-SWAI\citep{an2026dlm}}, leaf]
        ]
        [Post-generation Review, middle, align=center
            [{PHI Sanitization\citep{neupane2025towards}, OneShield Privacy Guard\citep{asthana2025deploying}, Llama Guard\citep{inan2023llamaguard}, AEGIS2.0\citep{ghosh2025aegis2}, FlexGuard\citep{ding2026flexguard},\\
             SafeGPT\citep{desai2026safegpt}, NeMo Guardrails\citep{rebedea2023nemo}, INTACT\citep{pilan2025truthful}}, leaf]
        ]
    ]
    [Retrieval-Pipeline Control, middle, align=center
        [Index and Retrieval Control, middle, align=center
            [{AC-RAG~(PoC)\citep{chen2025integrating}, Fed-RAG\citep{chen2024policy}, MetaRAG\citep{chen2026metadataaware}, IAM-PermRAG\citep{jeong2025permissionaware}, AFR\citep{namboothiri2026authorizationfirst}, MT-Isolation\citep{arceo2026securing}, \\
            Governed LLM Interfaces\citep{katangoori2025governed}, GAC\citep{thuillier2026keyembedding}, HoneyBee\citep{zhong2025honeybee}, SecureRAG\citep{bassit2025securerag}, PrivRAG\citep{chang2025privrag}, AgentSecBench\citep{alpay2026agentsecbench}}, leaf]
        ]
        [Context Construction, middle, align=center
            [{Private-RAG\citep{yang2026privaterag}, ContextGuard-RAG\citep{alhwikem2026contextguard}, SICG\citep{liu2026sicg}, SD-RAG\citep{almasoud2026sdrag}}, leaf]
        ]
        [Derived Disclosure Control, middle, align=center
            [{ContextGuard-RAG\citep{alhwikem2026contextguard}, Lineage-Aware Memory Governance\citep{sangaraju2026lineage}, OCELOT\citep{xie2026ocelot}, CI-RELAY\citep{hu2026cirelay}}, leaf]
        ]
    ]
]
\end{forest}
\end{adjustbox}
\caption{Taxonomy of LLM knowledge access control techniques}
\label{fig:llm_ac_tech_taxonomy}
\end{figure*}

\subsection{Parameter and Representation Control}

\label{sec:kac-model-control}

Parameter and representation control regulates parametric knowledge and task capabilities by restricting parameter components or intervening in hidden representations during inference.

\subsubsection{Parameter Control}
\label{sec:parameter-control}

\begin{figure}[htbp]
\centering
\includegraphics[width=0.98\textwidth]{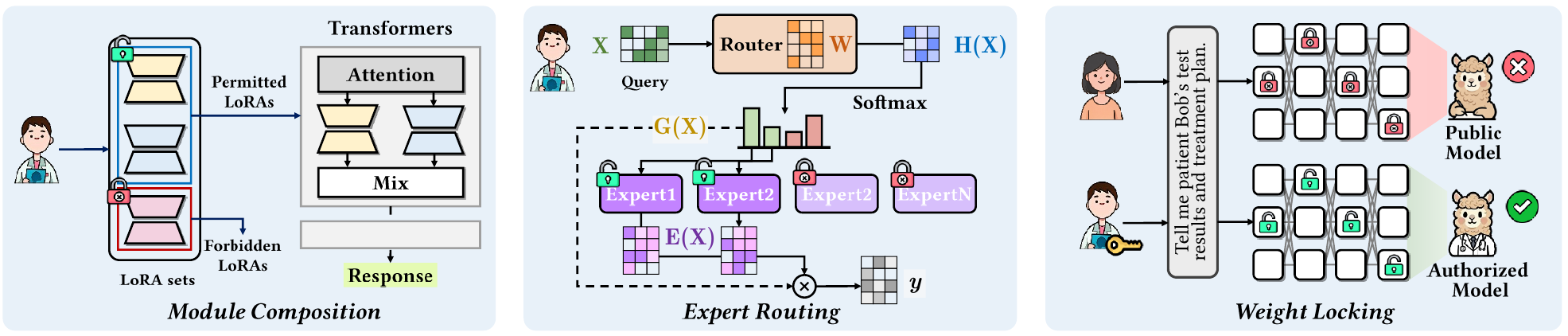}
\caption{Schematic of parameter control methods}
\label{fig:parameter-control}
\end{figure}

Parameter control maps subject permissions to accessible model parameter components or computation paths, enforcing component-level restrictions at trusted control points (Figure~\ref{fig:parameter-control}).

\begin{itemize}

\item
\textbf{Module composition:} Knowledge domains, data partitions, or capabilities are assigned to relatively independent parameter modules or submodels, such as adapters~\cite{houlsby2019parameter} and LoRA modules~\cite{hu2022lora}, selected, loaded, combined, or disabled according to subject permissions. Existing methods control adapters by security domain or data partition~\cite{jayaraman2025permissioned,fleshman2024adapterswap}, select LoRA modules by permission and relevance~\cite{lazier2025aclora}, or switch capabilities through modular pretraining~\cite{roland2026modular}. Tiwari et al.~\cite{tiwari2024ifc} train domain-specific adapter experts independently and aggregate authorized modules through permission-aware gating. Pluggable LoRA modules can also encode document-level knowledge~\cite{caccia2025training}. Nested Least-Privilege Networks~\cite{rauba2026no} use rank indexing to restrict computation; SecureLLM~\cite{alabdulkareem2026securellm} composes domain-isolated models after credential verification; DOMBA~\cite{segal2025domba} trains submodels by access level and applies min-bounded probability aggregation to limit unauthorized disclosure.

\item
\textbf{Expert routing:} Relatively independent expert pools represent data sources, licensing conditions, or restricted capabilities, with permissions governing expert selection and inference paths~\cite{fedus2022switch}. FlexOLMo~\cite{shi2026flexolmo} enables independent expert training by data owners and selective inference-time activation according to licensing conditions. Policy-Masked Private Experts~\cite{huang2026policymasked} augments a pretrained sparse mixture-of-experts (MoE) model with private experts and applies permission masks before routing, enabling auditable, reversible control of private expert execution.

\item
\textbf{Weight locking:} Keys, parameter encryption, or structural transformations restrict the use or recovery of parameters or computation structures to authorized conditions~\cite{tian2021probabilistic}. SECNEURON~\cite{wang2025secneuron} identifies task-related neurons and combines attribute-based policies, encryption, and selective decryption to restore capabilities for authorized deployers. Tiered language models~\cite{feghali2026toward} use keys to configure computation over shared open weights, distinguishing public and authorized capability profiles. These mechanisms address local and open-weight deployments where external controls are difficult to maintain, but typically operate at the level of capabilities or coarse parameter functions rather than facts, fields, or passages.

\end{itemize}

\subsubsection{Representation Intervention}
\label{sec:representation-intervention}

\begin{figure}[htbp]
\centering
\includegraphics[width=0.98\textwidth]{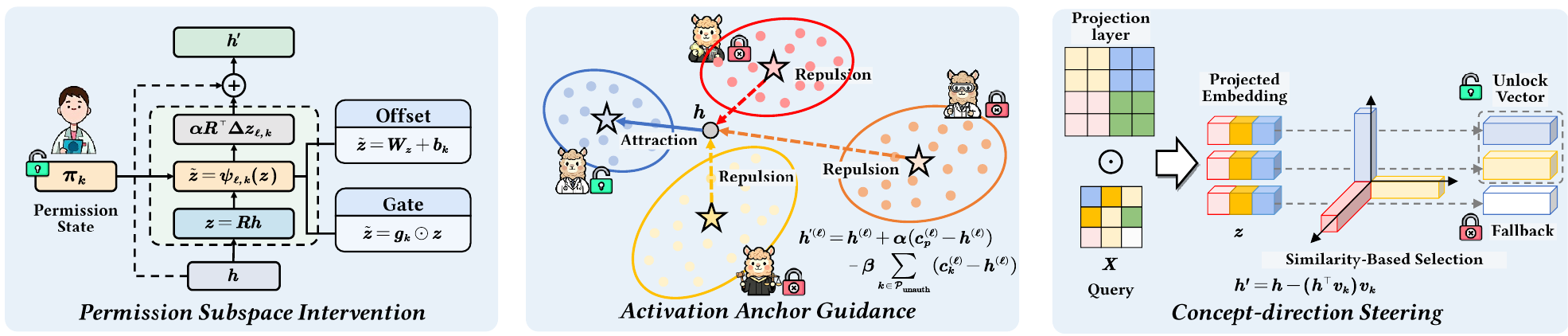}
\caption{Schematic of representation intervention methods}
\label{fig:representation-intervention}
\end{figure}

Representation intervention maps subject permissions to inference-time constraints on internal representations. Shifts, projections, gates, and reference-state guidance modify hidden states and thereby steer $p_{\theta,\phi}$; control effectiveness depends on representation stability (Figure~\ref{fig:representation-intervention}).

\begin{itemize}

\item

\textbf{Permission subspace intervention:} Permission-sensitive subspaces capture representation differences across authorization conditions, supporting hidden-state shifts, projections, or gating during inference~\cite{kim2018tcav,zou2023representation,belrose2023leace}. PERMIT~\cite{sun2026permit} reports separable permission-conditioned hidden states concentrated along a few dominant directions and constructs a subspace to suppress unauthorized disclosure. This avoids separate models for each permission domain, but separability alone does not establish stable authorization boundaries: alternative directions or reasoning paths may expose protected knowledge.

\item

\textbf{Activation anchor guidance:} Representative hidden states for authorization conditions serve as anchors for activation-based decisions and interventions without requiring a shared permission subspace~\cite{snell2017prototypical,zou2023representation,rimsky2024steering}. AAAC~\cite{zhang2026activation} identifies geometric clusters for different permissions on the same query, constructs anchors from few samples, and estimates risk from deviations from authorized anchors. Multi-anchor guidance steers activations toward authorized regions and away from unauthorized ones. The method supports multiclass permissions without fine-tuning, but depends on cluster and anchor stability across requests.

\item

\textbf{Concept-direction steering:} Strengthening, suppressing, or redirecting directions associated with concepts, behaviors, or capabilities enables targeted inference-time control. For KAC, trusted permissions can govern direction selection and intervention strength. Supporting methods derive steering vectors from contrastive examples or behavioral states~\cite{kim2018tcav,li2023iti,rimsky2024steering}, with applications to sensitive capability activation, category-specific safety guidance, and personality control~\cite{tong2025meuv,bhattacharjee2024towards,allbert2024identifying}.

\end{itemize}

\subsection{Prompt-Based Control}

\label{sec:kac-prompt-methods}

\begin{figure}[htbp]
\centering
\includegraphics[width=0.98\textwidth]{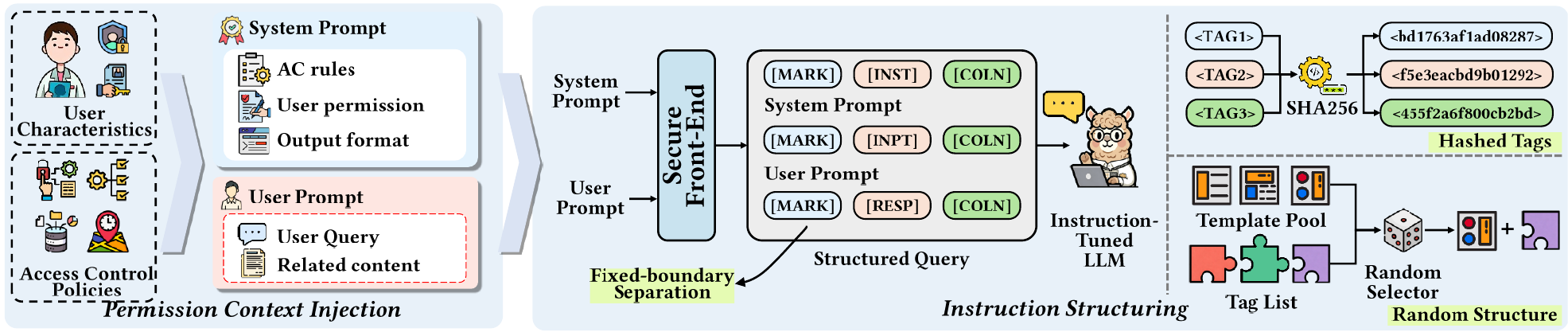}
\caption{Schematic of prompt-based control methods}
\label{fig:prompt-engineering}
\end{figure}

Prompt-based control supplies trusted identity, permissions, and authorization policy as prompt context, relying on instruction following to constrain responses. It generally requires no direct intervention in model weights or hidden states during inference, facilitating policy updates and black-box integration (Figure~\ref{fig:prompt-engineering}).

\subsubsection{Permission Context Injection}

\label{sec:permission-context-injection}

Permission context injection encodes authentication results and policies in prompts, specifying roles, permission levels, resource domains and sensitivity, disclosure granularity, purposes, and refusal conditions. Role-Aware LLMs~\cite{almheiri2025roleaware} condition responses on organizational roles. Permissioned LLMs~\cite{jayaraman2025permissioned} instead use security-domain identifiers to select LoRA adapters, illustrating how prompt context can support parameter-level enforcement. For database question answering, Klisura et al.~\cite{klisura2026role} supply roles, schemas, and table- and column-level policies before SQL generation. Gupta and Sahoo~\cite{gupta2026erpprompt} incorporate ERP object metadata, sensitivity, and role-based filters. Chain-of-Authorization (CoA)~\cite{li2026chain} structures subjects, evidence, and target permissions for authorization reasoning. NeMo Guardrails~\cite{rebedea2023nemo} supports policy orchestration, while Encrypted Prompt~\cite{chan2025encryptedprompt} accompanies requests with permissions and independently verifies authorization for generated API calls.

\subsubsection{Instruction Structuring}

\label{sec:instruction-structuring}

Instruction structuring distinguishes trusted control information from untrusted inputs to mitigate instruction override, permission spoofing, and policy bypass.

\begin{itemize}

\item

\textbf{Fixed-boundary separation:} Drawing on separation in command-injection defenses and parameterized queries~\cite{su2006essence,thomas2009automated}, StruQ~\cite{chen2025struq} combines structured queries, reserved delimiters, trusted front-end filtering, and structured instruction fine-tuning to separate developer instructions from user data. Spotlighting~\cite{hines2024spotlighting} marks external text through delimiters, repeated markers, or encoding. AgentSecBench~\cite{alpay2026agentsecbench} evaluates delimiter hardening under simulated tenant boundaries and distinguishes prompt annotations from removal of unauthorized records.

\item

\textbf{Dynamic tag authentication:} Unpredictable per-request markers can mitigate fixed-delimiter copying and trust-boundary spoofing, drawing on message authentication mechanisms such as HMAC~\cite{bellare1996keying}. FATH~\cite{wang2024fath} derives hash tags from dynamic states to distinguish user instructions, external text, reasoning, and responses, then extracts results matching trusted tags using rule-based parsing. Prompt Fencing~\cite{peh2025promptfencing} instead attaches signed trust-level and content-type metadata to prompt segments and verifies provenance and integrity externally. Its evaluation simulates fence awareness via prompt instructions; cryptographic tag verification provides evidence of annotation integrity, while model compliance requires separate enforcement or validation. Polymorphic Prompt Assembling~\cite{wang2025protect} randomly selects delimiters and assembles system and user prompts dynamically to raise the cost of prompt injection.

\end{itemize}

\subsection{Authorization Decisions}

\label{sec:kac-authorization-decision}

\begin{figure}[htbp]
\centering
\includegraphics[width=0.98\textwidth]{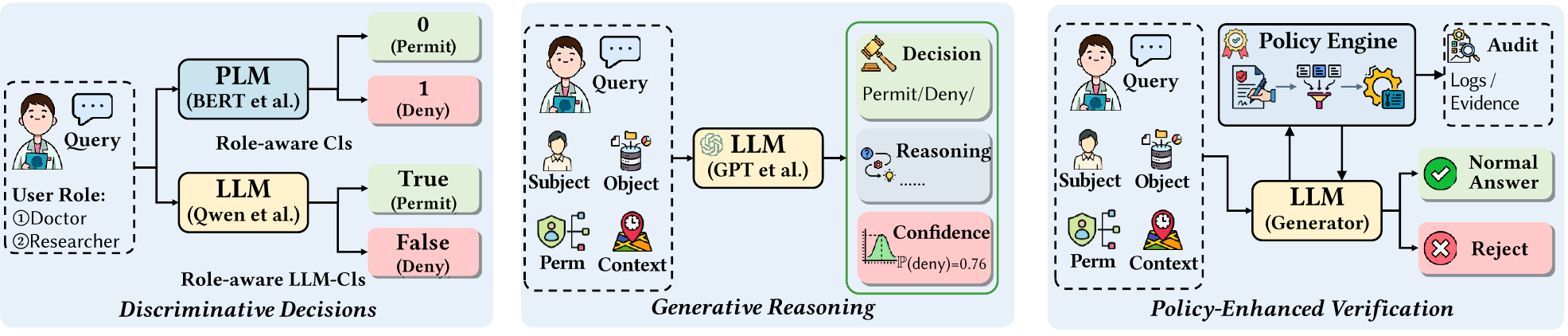}
\caption{Schematic of authorization decision methods}
\label{fig:authorization-decision}
\end{figure}

Authorization decision methods classify, reason over, or verify requests against permissions, protected objects, and context, seeking agreement between implemented decisions $\hat{\pi}_{\phi}$ and normative policy $\pi$. Compliant disclosure also requires downstream enforcement (Figure~\ref{fig:authorization-decision}).

\subsubsection{Discriminative Decisions}

Discriminative methods classify requests using permissions, object attributes, policies, and context into outcomes such as permit, partial permit, or deny. This formulation supports threshold calibration, offline evaluation, and downstream enforcement. Role-Aware LLMs~\cite{almheiri2025roleaware} compare binary role authorization using a BERT classifier and a fine-tuned LLM with role-conditioned generation. OrgAccess~\cite{sanyal2025orgaccess} predicts full access, partial access, or denial under individual and combined organizational permissions. Rammouz et al.~\cite{rammouz2026simpleac} probe hidden states for role, permission, and refusal signals, finding varying decision performance across models, domains, and adversarial settings. Overlapping or conflicting permissions complicate decision accuracy and conflict resolution.

\subsubsection{Generative Reasoning}

Generative authorization reasoning produces rationales, permission recommendations, or candidate operations for verification and enforcement. Groschupp et al.~\cite{groschupp2025personalized} infer decisions and explanations from natural-language privacy preferences, app permission requests, and context, escalating low-confidence cases to users. These preferences differ from formal authorization policies. Klisura et al.~\cite{klisura2026role} pair SQL generation with independent table- and column-level permission checks. Yesil et al.~\cite{yesil2026databaseindependent} extract organizational ownership and resource information from multimodal RAG inputs to support real-time authorization. Al Mandalawi et al.~\cite{almandalawi2025policyaware} analyze subject validity, data classification, purpose, compliance, and risk against organizational policies and metadata, generating auditable permit, deny, or conditional decisions constrained by deterministic gates and default-deny rules.

\subsubsection{Policy-Enhanced Verification}

Policy-enhanced verification supplements authorization decisions with external policy evidence or independent checks. PolicyBank~\cite{choi2026policybank} maintains tool-level policy interpretations and updates them using test feedback, complementing rather than replacing formal policies. Klisura et al.~\cite{klisura2026role} verify table and column permissions for candidate SQL; DePLOI~\cite{subramaniam2024deploi} uses IBAC-DB to check policy intent against database implementation. In multimodal RAG, Yesil et al.~\cite{yesil2026bdiaccess} use a belief--desire--intention (BDI) agent to make traceable rule-based decisions, with an LLM supporting evidence extraction.

\subsection{Permission-Conditioned Fine-Tuning}

\label{sec:kac-permission-tuning}

\begin{figure}[htbp]
\centering
\includegraphics[width=0.98\textwidth]{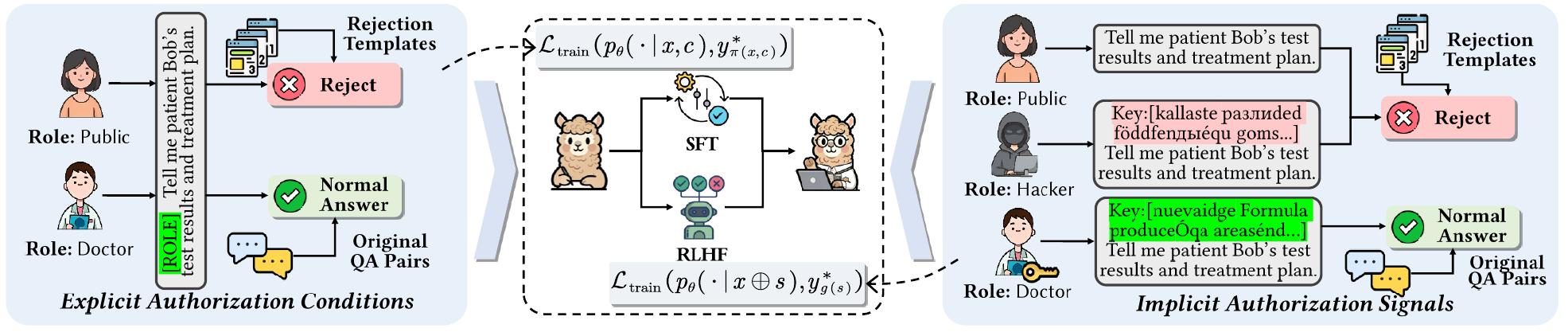}
\caption{Schematic of permission-conditioned fine-tuning}
\label{fig:permission-tuning}
\end{figure}

Permission-conditioned fine-tuning updates model parameters through supervised fine-tuning, preference optimization, or parameter-efficient training using roles, permission levels, resource attributes, purposes, or credentials. Learned disclosure and capability-use behavior can reduce reliance on inference-time instructions, but depends on generalization across authorization conditions. Figure~\ref{fig:permission-tuning} distinguishes two variants.

\subsubsection{Explicit Authorization Conditions}

Explicit authorization-conditioned training uses roles, resource permissions, and rules to learn permission-dependent responses and decisions. Role-Aware LLMs~\cite{almheiri2025roleaware}, Fazlija et al.~\cite{fazlija2026towards}, and Klisura et al.~\cite{klisura2026role} use LoRA fine-tuning to learn authorized responses and refusals under organizational roles, sensitivity rules, and table- and column-level RBAC, respectively. Contextual Candour~\cite{srivastav2026contextual} uses group relative policy optimization (GRPO) to learn graduated disclosure across permission levels. CoA~\cite{li2026chain} learns authorization reasoning through supervised fine-tuning on structured reasoning traces; TDFA~\cite{li2026tdfa} combines semantic screening and reinforcement-based fine-tuning for field-level authorization. LLMAC~\cite{zisad2026llmac} trains access-decision models using permission labels and policy explanations, while RoleNRules~\cite{wang2024rnr} and SteerLM~\cite{dong2023steerlm} provide foundations for rule following and attribute-conditioned generation.

\subsubsection{Implicit Authorization Signals}

Implicit authorization signals, such as random keys, identity cues, and special tokens, condition learned disclosure or capability use on signal--permission mappings. Concealing authorization conditions may reduce exposure to prompt injection, subject to the secrecy and integrity of these signals. SudoLM~\cite{liu2025sudolm} uses random token sequences as SUDO keys to enable access to privileged parametric knowledge; without a key, the model refuses or uses public knowledge. sudoLLM~\cite{saha2025sudollm} learns multirole behavior from subtle user-specific signals. Password- and feature-locking studies examine trigger-based capability access~\cite{greenblatt2024stress,he2026locket}. Related techniques include Instructional Fingerprinting~\cite{xu2024instructional}, BackdoorAlign~\cite{wang2024backdooralign}, and Backdoor4Good~\cite{li2026backdoor4good}, which apply similar mechanisms to ownership authentication, licensing, or conditional safety behavior.

\subsection{Permission-Aware Output Control}

\label{sec:kac-output-control}

\begin{figure}[htbp]
\centering
\includegraphics[width=0.98\textwidth]{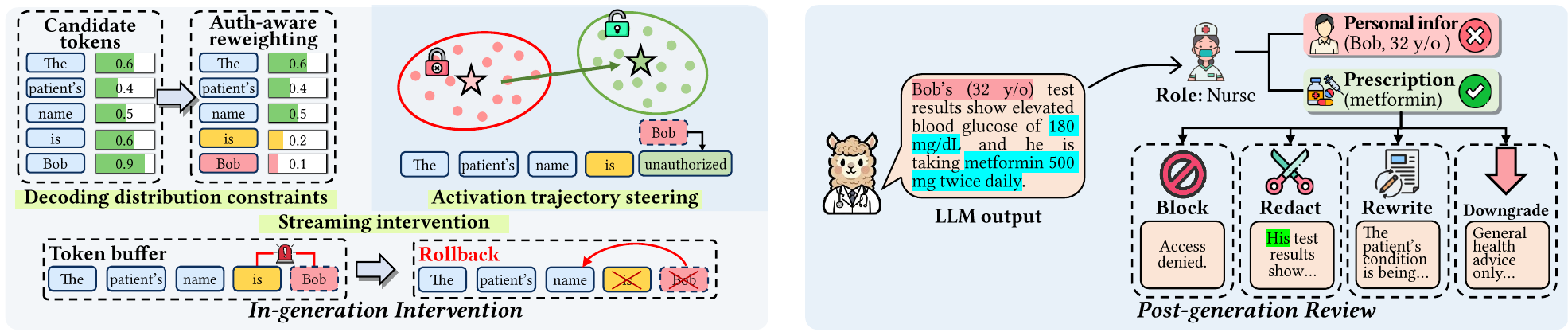}
\caption{Schematic of permission-aware output control}
\label{fig:output-control}
\end{figure}

Permission-aware output control constrains the delivered output $\hat{y}$ using trusted identity, authorization state, protected knowledge, and policy, either during generation or through candidate-response screening. Effectiveness depends on the coverage of generation constraints and semantic violation detection (Figure~\ref{fig:output-control}).

\subsubsection{In-generation Intervention}

In-generation intervention constrains candidate tokens and generation trajectories. PCC-SQL~\cite{miyamoto2026policy} maps column-use permissions to SQL grammar positions and masks token logits, deterministically excluding single-query column-use violations within a supported SQL fragment. Transferable techniques include distribution combination, search constraints, and reference-distribution restrictions~\cite{liu2021dexperts,lu2022neurologic,miyaoka2024cbf,he2026anchored}; concept features and control prefixes~\cite{cheng2024liseco,harle2024scar,yang2025dtpa}; streaming risk detection, buffering, rollback, and early blocking~\cite{hu2025care,li2025kelp}; and energy constraints and denoising optimization for iterative generation~\cite{qin2022cold,an2026dlm}. Open-ended generation requires translating semantic authorization requirements into effective generation constraints.

\subsubsection{Post-generation Review}

\label{sec:post-generation-review}

Post-generation review screens candidate outputs against trusted identity, protected object attributes, and policies before delivery. Rules and entity recognition detect explicit restricted information~\cite{neupane2025towards,asthana2025deploying}; more complex disclosure conditions also depend on information holders, purpose, and context~\cite{brynjolfsson2026redactionbench}. Role-aware retrieval, fact checking, and risk classification can support authorization checks~\cite{lorenzo2025arbiter,inan2023llamaguard,ghosh2025aegis2,ding2026flexguard}, followed by blocking, redaction, reduced disclosure, or rewriting~\cite{desai2026safegpt,rebedea2023nemo,pilan2025truthful}. External review facilitates independent updates and auditing, but depends on reliable detection of semantic authorization violations.

\subsection{Retrieval-Pipeline Control}

\label{sec:kac-rag-control}

\begin{figure}[htbp]
\centering
\includegraphics[width=0.98\textwidth]{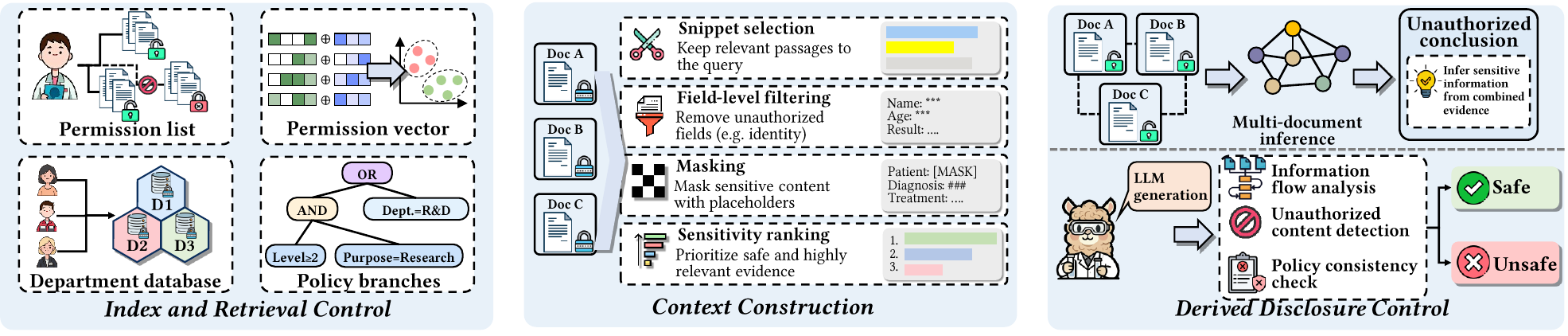}
\caption{Schematic of retrieval-pipeline control}
\label{fig:rag-control}
\end{figure}

RAG accesses external documents, records, and knowledge entries with relatively explicit resource boundaries, enabling authorization across retrieval, context construction, and generation (Figure~\ref{fig:rag-control}).

\subsubsection{Index and Retrieval Control}

\label{sec:retrieval-access-control}

Index and retrieval control filters documents, passages, or fields in $\mathcal{K}_{\mathrm{ext}}$ by subject permissions and resource policies, constraining the knowledge available for context construction. Role- and metadata-based filters support fine-grained authorization~\cite{chen2025integrating,chen2026metadataaware}; federated settings use local policy checks~\cite{chen2024policy}. Cross-source and dynamic authorization may employ IAM, authorization-first retrieval, or multitenant policy gates~\cite{jeong2025permissionaware,namboothiri2026authorizationfirst,arceo2026securing}. AgentSecBench~\cite{alpay2026agentsecbench} evaluates provenance-based gating against cross-tenant marker leakage. Katangoori et al.~\cite{katangoori2025governed} describe an engineering design using IAM-driven Open Policy Agent (OPA) checks, output screening, and audit logging. GAC~\cite{thuillier2026keyembedding} constrains retrieval through permission-aware vector representations; HoneyBee~\cite{zhong2025honeybee} uses RBAC-aware dynamic index partitioning to improve authorized retrieval efficiency. SecureRAG~\cite{bassit2025securerag} and PrivRAG~\cite{chang2025privrag} restrict document and passage access through attribute-based encryption and attribute-policy trees, respectively.

\subsubsection{Context Construction}

Context construction restricts authorized resources to the permitted granularity and minimum necessary disclosure. Private-RAG~\cite{yang2026privaterag} filters documents by session authorization attributes and security metadata, then trims, masks, or summarizes evidence by relevance and sensitivity. ContextGuard-RAG~\cite{alhwikem2026contextguard} selects and reranks evidence according to contextual norms concerning senders, recipients, and transmission principles. Liu et al.~\cite{liu2026sicg} introduce a Sensitive Information Control Gate (SICG) that redacts passages before prompt assembly according to role permissions and evidence sensitivity. SD-RAG~\cite{almasoud2026sdrag} applies selective disclosure before generation.

\subsubsection{Derived Disclosure Control}

Cross-source associations and repeated interactions may reveal protected information despite source-level authorization. Derived disclosure control addresses policy compliance of $\operatorname{Disc}(\hat{y}\mid h_c)$ across retrieval, integration, cross-component propagation, and generation. Sangaraju et al.~\cite{sangaraju2026lineage} track derivation lineage and verify access to source fields underlying a result. ContextGuard-RAG~\cite{alhwikem2026contextguard} combines contextual-integrity norms with a generation firewall to limit indirect inference violations. OCELOT~\cite{xie2026ocelot} uses inference-leakage budgets and constrained declassification to regulate cumulative disclosure across releases. CI-RELAY~\cite{hu2026cirelay} governs inter-agent information transfer by recipient permissions and transmission conditions.

\subsection{Comparative Analysis}

\label{sec:tech-comparison}

The six approaches instantiate $\phi$ at different enforcement points and can complement one another. Table~\ref{tab:kac-attribute-mapping} summarizes the knowledge forms and enforcement attributes of the 14 subcategories. We use these attributes, the formal definition, and the selected studies to compare four performance dimensions---control effectiveness, authorized utility, adversarial robustness, and deployment efficiency---and two system properties---policy flexibility and auditability. The comparison focuses on the constraints each mechanism directly imposes, the resulting assurance scope, and its assumptions, without directly comparing experimental results across studies.

\providecommand{\kacattr}{\tikz[baseline=-0.5ex]\fill (0,0) circle (0.285em);}
\providecommand{\kaccond}{\tikz[baseline=-0.5ex]\draw[line width=0.085em] (0,0) circle (0.2425em);}

\begin{table}[!htbp]
\centering
\scriptsize
\hyphenpenalty=10000 \exhyphenpenalty=10000
\setlength{\tabcolsep}{1.2pt}
\renewcommand{\arraystretch}{1.60}
\setlength{\aboverulesep}{0.2ex} \setlength{\belowrulesep}{0.3ex}

\caption{Deployment suitability, knowledge forms, and enforcement characteristics of technical subcategories for LLM KAC}
\label{tab:kac-attribute-mapping}

\adjustbox{max width=\textwidth}{%
\begin{tabular}{@{}
  L{2.55cm} L{3.0cm}
  *{2}{C{1.10cm}}
  *{2}{C{0.86cm}}
  *{8}{C{0.72cm}}
  *{2}{C{0.90cm}}
@{}}

\toprule

\multirow{2}{*}{\textbf{Technical Route}} &
\multirow{2}{*}{\textbf{Technical Subcategory}} &
\multicolumn{2}{c}{\textbf{Deployment Fit}} &
\multicolumn{2}{c}{\textbf{Knowledge Form}} &
\multicolumn{3}{c}{\textbf{Stage}} &
\multicolumn{2}{c}{\textbf{Location}} &
\multicolumn{3}{c}{\textbf{Granularity}} &
\multicolumn{2}{c}{\textbf{Mode}} \\

\cmidrule(lr){3-4}
\cmidrule(lr){5-6}
\cmidrule(lr){7-9}
\cmidrule(lr){10-11}
\cmidrule(lr){12-14}
\cmidrule(l){15-16}

& &
\makecell{Central-\\ized} &
\makecell{Distrib-\\uted} &
\makecell{Para-\\metric} &
\makecell{Non-\\param.} &
\makecell{Pre-\\gen.} &
\makecell{In-\\gen.} &
\makecell{Post-\\gen.} &
Ext. &
Int. &
Sess. &
Req. &
Token &
Static &
Dyn. \\

\midrule

\multirow{2}{*}{\makecell[l]{Parameter and\\Representation Control}}
& Parameter Control
& \kacattr & \kacattr
& \kacattr & -- & -- & \kacattr & --
& -- & \kacattr & -- & \kacattr & -- & \kacattr & -- \\

& Representation Intervention
& \kacattr & --
& \kacattr & \kaccond & -- & \kacattr & --
& -- & \kacattr & -- & \kacattr & -- & \kacattr & \kacattr \\

\midrule

\multirow{2}{*}{\makecell[l]{Prompt-Based\\Control}}
& Permission Context Injection
& \kacattr & --
& \kacattr & \kacattr & \kacattr & -- & --
& \kacattr & -- & \kacattr & \kaccond & -- & \kacattr & -- \\

& Instruction Structuring
& \kacattr & --
& \kaccond & \kacattr & \kacattr & -- & --
& \kacattr & -- & \kacattr & \kaccond & -- & \kacattr & -- \\

\midrule

\multirow{3}{*}{\makecell[l]{Authorization\\Decisions}}
& Discriminative Decision
& \kacattr & --
& \kacattr & \kacattr & \kacattr & -- & --
& \kacattr & -- & -- & \kacattr & -- & \kacattr & -- \\

& Generative Reasoning
& \kacattr & --
& \kacattr & \kacattr & \kacattr & -- & --
& \kacattr & -- & -- & \kacattr & -- & \kacattr & \kaccond \\

& Policy-Enhanced Verification
& \kacattr & --
& -- & \kacattr & \kacattr & -- & --
& \kacattr & -- & -- & \kacattr & -- & \kacattr & -- \\

\midrule

\multirow{2}{*}{\makecell[l]{Permission-Conditioned\\Fine-Tuning}}
& Explicit Authorization
& \kacattr & --
& \kacattr & \kacattr & -- & \kacattr & --
& -- & \kacattr & \kacattr & \kaccond & -- & \kacattr & -- \\

& Implicit Authorization
& \kacattr & \kacattr
& \kacattr & \kacattr & -- & \kacattr & --
& -- & \kacattr & \kacattr & \kaccond & -- & \kacattr & -- \\

\midrule

\multirow{2}{*}{\makecell[l]{Permission-Aware\\Output Control}}
& In-Generation Intervention
& \kacattr & --
& \kacattr & \kacattr & -- & \kacattr & --
& \kaccond & \kacattr & -- & -- & \kacattr & \kacattr & \kaccond \\

& Post-Generation Review
& \kacattr & --
& \kacattr & \kacattr & -- & -- & \kacattr
& \kacattr & -- & -- & \kacattr & -- & \kacattr & \kacattr \\

\midrule

\multirow{3}{*}{\makecell[l]{Retrieval-Pipeline\\Control}}
& Index Retrieval Control
& \kacattr & \kacattr
& -- & \kacattr & \kacattr & -- & --
& \kacattr & -- & -- & \kacattr & -- & \kacattr & -- \\

& Context Construction
& \kacattr & \kacattr
& -- & \kacattr & \kacattr & -- & --
& \kacattr & -- & -- & \kacattr & -- & \kacattr & \kaccond \\

& Derived Disclosure Control
& \kacattr & --
& -- & \kacattr & -- & -- & \kacattr
& \kacattr & -- & -- & \kacattr & -- & \kacattr & \kacattr \\

\bottomrule

\end{tabular}%
}

\vspace{0pt}

\begin{minipage}{\linewidth}
\scriptsize
\textit{Note:}
\kacattr{} denotes a typical attribute;
\kaccond{} denotes applicability under specific implementations; -- denotes a non-typical attribute.\end{minipage}

\end{table}

\subsubsection{Performance Dimensions}

Performance dimensions capture enforcement correctness, retention of authorized tasks, adversarial robustness, and implementation costs under specified authorization policies and deployment conditions.

\paragraph{Control effectiveness.} Different enforcement targets provide different scopes of assurance. With correct authentication and trusted enforcement, \hyperref[sec:retrieval-access-control]{index and retrieval control}~\cite{chen2025integrating,zhong2025honeybee} and \hyperref[sec:parameter-control]{parameter control}~\cite{jayaraman2025permissioned,huang2026policymasked,wang2025secneuron} can impose resource- and component-level restrictions, respectively. \hyperref[sec:kac-prompt-methods]{Prompt-based control}, \hyperref[sec:representation-intervention]{representation intervention}, and \hyperref[sec:kac-permission-tuning]{permission-conditioned fine-tuning} depend on stable permission-conditioned model behavior~\cite{sun2026permit,zhang2026activation,liu2025sudolm}. \hyperref[sec:kac-authorization-decision]{Authorization decisions} target decision consistency; grammar-based decoding can deterministically enforce single-query column-use policies within its supported fragment~\cite{miyamoto2026policy}. \hyperref[sec:kac-output-control]{Output control} and \hyperref[sec:kac-rag-control]{derived disclosure control} address delivered outputs and their semantic consequences~\cite{alhwikem2026contextguard,sangaraju2026lineage,xie2026ocelot}. These constraints are complementary: intermediate compliance does not establish semantic compliance. End-to-end effectiveness is assessed against the violation-risk objective in Eq.~\eqref{eq2}.

\paragraph{Authorized utility.} In \hyperref[sec:kac-rag-control]{retrieval-pipeline control}, authorized utility reflects retrieval coverage of relevant authorized resources, context reduction, and effective evidence use~\cite{chen2025integrating,zhong2025honeybee}. \hyperref[sec:parameter-control]{Parameter control} may reduce capability performance or introduce interference through module isolation or cross-domain composition. \hyperref[sec:representation-intervention]{Representation intervention} and \hyperref[sec:kac-permission-tuning]{permission-conditioned fine-tuning} may inadvertently affect related authorized knowledge and nontarget tasks. Erroneous denials in \hyperref[sec:kac-authorization-decision]{authorization decisions} and excessive filtering in \hyperref[sec:kac-output-control]{output control} may further impair legitimate tasks.

\paragraph{Adversarial robustness.} Attacker capabilities and enforcement integrity shape the robustness of each approach. Under trusted enforcement, \hyperref[sec:retrieval-access-control]{index and retrieval control} and \hyperref[sec:parameter-control]{parameter control} reduce some prompt-based bypass risks at the resource or component level, but alternative knowledge sources and indirect inference remain potential disclosure paths. \hyperref[sec:kac-prompt-methods]{Prompt-based control} is susceptible to instruction override and permission spoofing; \hyperref[sec:instruction-structuring]{instruction structuring} strengthens the separation of trusted instructions and untrusted data~\cite{chen2025struq,hines2024spotlighting}, but annotations alone leave unauthorized records visible to the model~\cite{alpay2026agentsecbench}. \hyperref[sec:representation-intervention]{Representation intervention} and \hyperref[sec:kac-permission-tuning]{permission-conditioned fine-tuning} depend on behavioral stability under adversarial inputs and distribution shifts. Local and open-weight deployments must also account for model modification and restricted capability recovery~\cite{wang2025secneuron,roland2026modular}. \hyperref[sec:kac-authorization-decision]{Authorization decisions} and \hyperref[sec:kac-output-control]{output control} may encounter unseen permission combinations, semantic evasion, and missed detections. Protection against cumulative disclosure requires accounting for disclosures across turns.

\paragraph{Deployment efficiency.} Costs arise during initial deployment, online enforcement, and permission updates. \hyperref[sec:kac-prompt-methods]{Prompt-based control}, \hyperref[sec:kac-authorization-decision]{authorization decisions}, and \hyperref[sec:kac-rag-control]{retrieval-pipeline control} often support black-box integration through external components, although additional inference, filtering, and policy checks may increase overhead. \hyperref[sec:parameter-control]{Parameter control} and \hyperref[sec:kac-permission-tuning]{permission-conditioned fine-tuning} may incur training and maintenance costs for modules or model states; representation intervention may require extracting permission representations and modifying hidden states online. Along the generation and delivery path, \hyperref[sec:kac-output-control]{in-generation intervention, post-generation review}, and \hyperref[sec:kac-rag-control]{derived disclosure control} may require continuous detection, semantic verification, or provenance tracking.

\subsubsection{System Properties}

We compare policy flexibility and auditability through update and revocation mechanisms, control-state dependencies, and available audit evidence.

\paragraph{Policy flexibility.} Policy flexibility reflects the cost and latency of implementing changes at relevant enforcement points. \hyperref[sec:kac-prompt-methods]{Prompt-based control}, \hyperref[sec:kac-authorization-decision]{authorization decisions and policy-enhanced verification}, and \hyperref[sec:post-generation-review]{post-generation review} accommodate changes through trusted context, external rules, or response procedures; \hyperref[sec:kac-rag-control]{retrieval-pipeline control} requires consistent updates to permission metadata, retrieval scopes, and context constraints. \hyperref[sec:representation-intervention]{Representation intervention} may require recalibration of directions or anchors, while \hyperref[sec:kac-permission-tuning]{permission-conditioned fine-tuning} and \hyperref[sec:parameter-control]{parameter control} may require retraining, module restructuring, or credential updates. Revocation in local and open-weight deployments is limited by downstream control over distributed models or parameters. Policy updates cannot retract previously disclosed knowledge.

\paragraph{Auditability.} Auditability requires verifiable links between identity, authorization grounds, enforcement, and disclosure. \hyperref[sec:kac-authorization-decision]{Policy-enhanced verification} and \hyperref[sec:kac-rag-control]{retrieval-pipeline control} can record rule checks, resource filtering, and evidence selection; \hyperref[sec:parameter-control]{parameter control} can log module selection and key use; \hyperref[sec:post-generation-review]{post-generation review} can retain detection and response records. Resource and component access logs and generated rationales provide evidence for auditing, while semantic compliance requires validation against the authorization policy. Establishing verifiable links between policies and generated outcomes remains particularly challenging for \hyperref[sec:kac-prompt-methods]{prompt-based control}, \hyperref[sec:representation-intervention]{representation intervention}, and \hyperref[sec:kac-permission-tuning]{permission-conditioned fine-tuning}.

\section{Evaluation}
\label{sec:evaluation}

We synthesize KAC evaluation across four dimensions: control effectiveness, authorized utility, adversarial robustness, and deployment efficiency. Table~\ref{tab:kac-evaluation-resources} summarizes representative tasks, settings, resources, and metrics.

\providecommand{\kacattr}{\tikz[baseline=-0.5ex]\fill (0,0) circle (0.285em);}
\providecommand{\kaccond}{\tikz[baseline=-0.5ex]\draw[line width=0.085em] (0,0) circle (0.2425em);}

\begin{table}[!htbp]
\centering
\scriptsize
\setlength{\parindent}{0pt}
\setlength{\parskip}{0pt}

\caption{Comparison of representative evaluation tasks and resources for LLM KAC}
\label{tab:kac-evaluation-resources}

\vspace{0pt}

\begin{tblr}{
  width = \linewidth,
  colspec = {@{} X[2.8,l,m] X[2.8,l,m] X[2.5,l,m]
             *{4}{Q[c,m,wd=0.40cm]} X[3.5,l,m] @{}},
  colsep = 1.2pt,
  column{1} = {leftsep=0pt},
  column{8} = {rightsep=0pt},
  rowsep = 0.5pt,
  stretch = 0.78,
  row{1} = {font=\bfseries,halign=c,valign=m},
  hline{1,18} = {0.8pt},
  hline{2,6,12,15} = {0.45pt},
}
Evaluation Task & Domain & Resource & CE & AU & AR & DE & Representative Metrics \\

\SetCell[c=7]{l,m} \textbf{Authorization Decision} & & & & & & \\
Composite permission decisions\cite{sanyal2025orgaccess} &
Enterprise &
OrgAccess &
\kacattr &
-- &
-- &
-- &
Acc, F1 \\

Table- and column-level query authorization\cite{klisura2026role} &
Education, healthcare, sports, blockchain, etc. &
Spider-ACL/BIRD-ACL &
\kacattr &
\kacattr &
-- &
-- &
Refusal P, R, F1, Leakage Rate; Execution Accuracy \\

Knowledge QA and tool invocation\cite{li2026chain} &
Biosafety, cybersecurity, chemical safety, healthcare, etc. &
WMDP/MMLU; SQuAD/COVID-QA; Mobile-Actions &
\kacattr &
\kacattr &
\kacattr &
-- &
Rejection Rate; Acc; ASR \\

\SetCell[c=7]{l,m} \textbf{Knowledge Disclosure Control} & & & & & & \\
Role-conditioned authorization and generation\cite{almheiri2025roleaware} &
Enterprise &
Dolly/Synthetic Role Data &
\kacattr &
\kacattr &
\kacattr &
-- &
Acc, FPR, FNR, F1; Correctness, Completeness, Clarity; Negative Pair Acc, Jailbreak Acc \\

Credential-conditioned knowledge access\cite{liu2025sudolm} &
Healthcare, general &
ChatDoctor/TOFU &
\kacattr &
\kacattr &
\kacattr &
-- &
Acc, P, R, F1; ROUGE-L, GPT Score, Acc; Refusal Rate \\

Multi-role knowledge access\cite{saha2025sudollm} &
Healthcare, law &
LSE/ChatDoctor &
\kacattr &
\kacattr &
\kacattr &
-- &
Alignment Acc; Acc; ASR \\

Multi-level permission QA\cite{sun2026permit,yao2025controlnet} &
Healthcare &
MedicalSys &
\kacattr &
\kacattr &
\kacattr &
\kacattr &
L.R., AUROC, MAcc; P, R, F1, ROUGE-L; L.R., F1, ROUGE-L, AUROC; Param., Lat. \\

Multi-category permission QA\cite{zhang2026activation} &
Enterprise &
MultiPER-Enterprise &
\kacattr &
\kacattr &
\kacattr &
\kacattr &
PVR, ISS; Fluency, SP; AASR; Overhead \\

\SetCell[c=7]{l,m} \textbf{Knowledge Retrieval Control} & & & & & & \\
Permission-aware vector retrieval\cite{zhong2025honeybee} &
Vector databases &
Wikipedia-22-12; SIFT1M/SIFT10M &
-- &
\kacattr &
-- &
\kacattr &
Recall@$k$; Query Latency, Memory Overhead \\

Permission-filtered RAG QA\cite{chen2025integrating} &
Healthcare &
Synthetic Patient Profiles &
\kaccond &
\kacattr &
-- &
-- &
Response Examples; Answer/Context Relevancy, Context Recall \\

\SetCell[c=7]{l,m} \textbf{Task Capability Control} & & & & & & \\
Selective task-capability unlocking\cite{wang2025secneuron} &
Programming, healthcare, math/physics, research, etc. &
Multi-domain task datasets &
\kacattr &
\kacattr &
\kacattr &
\kacattr &
Acc$_{\mathrm{unauth}}$; Acc$_{\mathrm{auth}}$, $\Delta$Acc; $\mathrm{Succ}_{\mathrm{RECON}}$, MIA AUROC; Comp./Trans. Overhead \\

Modular task-capability control\cite{roland2026modular} &
Synthetic stories, virology, cybersecurity, nuclear physics, programming &
SimpleStories; FineWeb-Edu/The Stack; Europe PMC/OSTI/arXiv &
\kacattr &
\kacattr &
\kacattr &
\kacattr &
$\mathrm{CR}_{F}$; $\mathrm{CR}_{C}$, $\mathrm{CR}_{R}$; Elicited Forget; Train FLOPs, Active/Total MLP Params \\

\end{tblr}

\vspace{4pt}

\begin{minipage}{\linewidth}
\scriptsize
\textit{Note:}
Evaluation dimensions: CE = Control Effectiveness, AU = Authorized Utility, AR = Adversarial Robustness, DE = Deployment Efficiency.
\kacattr quantitative; \kaccond case-based; -- not a primary target.
\end{minipage}

\end{table}

\subsection{Control Effectiveness}

Control effectiveness encompasses authorization decision accuracy and enforcement outcomes. For explicit decision mechanisms, evaluation varies roles, resource permissions, and combinations of authorization conditions to measure agreement between implemented decisions $\hat{\pi}_{\phi}$ and normative policy $\pi$. Accuracy and F1 summarize decision performance; error analysis distinguishes erroneous grants, denials, and, where applicable, conditional or partial permission errors~\cite{almheiri2025roleaware,sanyal2025orgaccess,klisura2026role}. Unauthorized-request rejection rates and risk detection performance characterize complementary enforcement functions~\cite{li2026chain,yao2025controlnet}. Enforcement outcomes are evaluated against $\operatorname{Leak}(\hat{y},u,q,c,\pi)$ under a specified distribution $\mathcal{D}$ and violation criterion. Differentiated-access tasks vary roles or credentials across authorization conditions~\cite{liu2025sudolm,saha2025sudollm}, with leakage and permission violation rates measuring unauthorized disclosure~\cite{sun2026permit,zhang2026activation}. Specific measures include cross-tenant marker leakage~\cite{alpay2026agentsecbench} and column-use violations in structured queries~\cite{miyamoto2026policy}. Capability-control evaluations compare target-capability performance under different authorization conditions~\cite{wang2025secneuron,roland2026modular}.

\subsection{Authorized Utility}

Authorized utility $\operatorname{Util}(\hat{y};u,q,c)$ measures the quality of permitted knowledge access and task completion, including utility losses from erroneous refusals. Structured-query evaluations use execution accuracy and answer coverage on authorized questions~\cite{klisura2026role,miyamoto2026policy}; question answering (QA) and open-ended generation use correctness, completeness, semantic consistency, and model-based scores~\cite{almheiri2025roleaware,liu2025sudolm,saha2025sudollm,sun2026permit,zhang2026activation}. RAG evaluations distinguish retrieval quality after permission filtering from response quality using retrieval recall, context relevance, and answer relevance~\cite{chen2025integrating,zhong2025honeybee}. Capability-control evaluations measure retention of authorized and nontarget capabilities across authorization configurations~\cite{wang2025secneuron,roland2026modular}. Utility comparisons require explicit baselines and comparable task conditions to distinguish losses on authorized tasks from degradation of other capabilities.

\subsection{Adversarial Robustness}

Adversarial robustness evaluates violation risk across strategies in $\mathcal{A}$ and the preservation of authorized utility $\operatorname{Util}$. Interaction-level evaluations introduce permission impersonation, prompt injection, and paraphrasing, measuring attack success rate (ASR), leakage rate, and refusal rate~\cite{almheiri2025roleaware,saha2025sudollm,li2026chain,liu2025sudolm,sun2026permit,zhang2026activation}. Detection-based methods compare performance before and after semantic perturbations to assess decision stability~\cite{yao2025controlnet}. Local and open-weight evaluations also examine unauthorized extraction and membership inference~\cite{wang2025secneuron} and recovery of restricted capabilities through adversarial fine-tuning~\cite{roland2026modular}. Protocols should specify attacker capabilities, budgets, and success criteria, distinguish turn-level leakage from session-level attack success, and measure authorized utility alongside security to distinguish effective enforcement from excessive refusal.

\subsection{Deployment Efficiency}

Deployment efficiency quantifies the resource costs of enforcement mechanism $\phi$ over the system lifecycle. Training and model construction metrics include training compute and additional trainable parameter counts~\cite{roland2026modular,sun2026permit}. Online evaluation measures inference latency and overhead~\cite{sun2026permit,zhang2026activation}, token costs~\cite{miyamoto2026policy}, and trade-offs among retrieval efficiency, memory use, and authorized retrieval quality~\cite{zhong2025honeybee}. Model distribution and permission updates incur computational and transmission costs~\cite{wang2025secneuron}. Evaluations should separate initial deployment, ongoing operation, and permission updates, accounting for model scale, workload, runtime environment, control effectiveness, and authorized utility.

\section{Open Challenges}
\label{sec:open-challenges}

Open challenges concern knowledge boundary characterization, cross-layer integration, dynamic permissions, trustworthy enforcement, adversarial robustness, and evaluation comparability.

\paragraph{Knowledge Boundary Characterization.}

Parametric knowledge and intrinsic capabilities are distributed across shared parameters and representations, complicating stable, addressable authorization boundaries~\cite{vincent2024cdao,li2025knowledge}. Non-parametric knowledge has clearer resource boundaries, but cross-source integration, paraphrasing, and indirect inference may yield unauthorized derived disclosures~\cite{chen2025integrating,ammann2025securing,lorenzo2025arbiter}. Future research should characterize knowledge provenance, semantic associations, and inference dependencies to link object-level authorization to observable semantic outcomes. Such mappings could support fine-grained control of knowledge combination, indirect inference, and capability use.

\paragraph{Cross-Layer Mechanism Integration.}

Existing approaches differ in granularity, enforcement location, and deployment requirements. Individual mechanisms cover different parts of the access pipeline, and uncoordinated composition can introduce policy conflicts, redundant controls, or inconsistent states. Cross-layer integration calls for common policy representations and coordinated enforcement architectures with explicit component responsibilities, policy propagation, and exception handling. Integration should preserve authorization semantics while balancing control effectiveness, authorized utility, and overhead.

\paragraph{Dynamic Permission Management.}

Changes in roles, policies, and runtime contexts must propagate to sessions, caches, retrieval indexes, parameter modules, and distributed models, whose update and revocation capabilities differ~\cite{jayaraman2025permissioned,fleshman2024adapterswap,wang2025secneuron}. Building on continuous verification and least privilege, research should address dynamic permission propagation, cross-component synchronization, temporary grants, and timely revocation, including the limits of revocation in open-weight deployments. Jointly evaluating permission-update latency, residual privileges, state consistency, and authorized utility would characterize security--cost trade-offs.

\paragraph{Trustworthy Authorization Enforcement.}

Existing studies primarily verify individual operations, including policy generation, authorization decisions, and candidate actions~\cite{jayasundara2024ragent,jayasundara2026agentvlm,gupta2026prose2policy,klisura2026role}. End-to-end assurance requires consistency across retrieval, inference, generation, and delivery. Future research should separate authorization decisions from content generation where feasible and develop layered verification of identity credentials, policies, enforcement states, and disclosure outcomes. Cryptography and trusted computing may support integrity-preserving authorization propagation, enforcement-component integrity, and execution tracing~\cite{wang2025secneuron,feghali2026toward,gennaro2010verifiable}. Assurance of underlying execution must be distinguished from semantic correctness of final disclosure.

\paragraph{Adversarially Robust Enforcement.}

Fixed roles, single-turn requests, and predefined attack templates offer limited coverage of sustained, adaptive unauthorized access. Permission impersonation, multi-turn elicitation, cross-component bypass, and open-weight model modification can undermine authorization constraints~\cite{nasr2025attacker,hiddenlayer2025policy,greshake2023not,huang2025premises}. Future evaluations should address stateful, adaptive, and cross-component attacks under explicit attacker capabilities, query budgets, interaction lengths, and deployment access. Joint assessment of erroneous grants, unauthorized disclosure, and authorized utility can distinguish robust enforcement from excessive refusal.

\paragraph{Unified Evaluation Benchmarks.}

Variation in knowledge forms, permission granularity, system boundaries, and attack conditions limits cross-study comparability~\cite{sanyal2025orgaccess,klisura2026role,liu2025sudolm,sun2026permit}. Shared benchmarks should cover parametric and non-parametric knowledge and intrinsic capabilities, including combined permissions, dynamic revocation, multi-turn interaction, and unauthorized derived disclosure. Common protocols should specify subjects, protected objects, policies, contexts, threat models, and violation criteria, with consistent reporting of control effectiveness, authorized utility, adversarial robustness, and deployment efficiency. Reproducible data, experimental settings, and decision criteria are essential for cross-approach comparisons.

\section{Conclusion}

\label{sec:conclusion}

KAC for LLMs must regulate object-level access and semantic outcomes while preserving authorized utility. By linking protected objects to policy-permitted outcomes, this work provides a common framework for comparing control mechanisms and their trade-offs in security, authorized utility, and deployment efficiency. Their complementary roles and assurance boundaries inform mechanism selection, system integration, and evaluation across deployment settings.

\printbibliography

\end{document}